\documentclass[12pt,draftclsnofoot,onecolumn]{IEEEtran}
\usepackage{amsmath,amssymb,amsfonts,amsthm}
\usepackage{graphicx}
\usepackage{cite}
\usepackage{booktabs}
\usepackage{xcolor}
\newcommand{\figref}[1]{Fig.~\ref{#1}}             
\newcommand{\tabref}[1]{Table~\ref{#1}}            
\newcommand{\secref}[1]{Section~\ref{#1}}          
\newcommand{\appref}[1]{Appendix~\ref{#1}}         
\newcommand{\thmref}[1]{Theorem~\ref{#1}}          
\newcommand{\lemref}[1]{Lemma~\ref{#1}}            
\newcommand{\propref}[1]{Proposition~\ref{#1}}     
\newcommand{\defref}[1]{Definition~\ref{#1}}       
\newcommand{\remref}[1]{Remark~\ref{#1}}           
\newcommand{\exref}[1]{Example~\ref{#1}}           

\newcommand{\CC}{\mathbb{C}}                       
\newcommand{\EE}{\mathbb{E}}                       
\newcommand{\tr}{\operatorname{tr}}                
\newcommand{\diag}{\operatorname{diag}}            
\newcommand{\ii}{\mathrm{i}}                       
\newcommand{\Trans}{^{\mathsf{T}}}                 
\newcommand{\msep}{;}                              

\newcommand{\ba}{\mathbf{a}}                       
\newcommand{\bb}{\mathbf{b}}                       
\newcommand{\bg}{\mathbf{g}}                       
\newcommand{\bh}{\mathbf{h}}                       
\newcommand{\bq}{\mathbf{q}}                       
\newcommand{\bs}{\mathbf{s}}                       
\newcommand{\bu}{\mathbf{u}}                       
\newcommand{\bv}{\mathbf{v}}                       
\newcommand{\bz}{\mathbf{z}}                       

\newcommand{\bA}{\mathbf{A}}                       
\newcommand{\bC}{\mathbf{C}}                       
\newcommand{\bD}{\mathbf{D}}                       
\newcommand{\bE}{\mathbf{E}}                       
\newcommand{\bG}{\mathbf{G}}                       
\newcommand{\bJ}{\mathbf{J}}                       
\newcommand{\bK}{\mathbf{K}}                       
\newcommand{\bL}{\mathbf{L}}                       
\newcommand{\bM}{\mathbf{M}}                       
\newcommand{\bP}{\mathbf{P}}                       
\newcommand{\bQ}{\mathbf{Q}}                       
\newcommand{\bS}{\mathbf{S}}                       
\newcommand{\bT}{\mathbf{T}}                       
\newcommand{\bU}{\mathbf{U}}                       
\newcommand{\bV}{\mathbf{V}}                       
\newcommand{\bW}{\mathbf{W}}                       
\newcommand{\bX}{\mathbf{X}}                       
\newcommand{\bY}{\mathbf{Y}}                       

\newcommand{\Nt}{N_{\mathrm{t}}}                   
\newcommand{\Nr}{N_{\mathrm{r}}}                   
\newcommand{\Tcoh}{T}                              
\newcommand{\Pb}{P_{\mathrm{b}}}                   
\newcommand{\Hb}{\mathbf{H}_{\mathrm{b}}}          
\newcommand{\Hall}{\mathbf{H}}                     
\newcommand{\xb}{\mathbf{x}_{\mathrm{b}}}          
\newcommand{\xtot}{\mathbf{x}}                     
\newcommand{\yv}{\mathbf{y}}                       
\newcommand{\Id}{\mathbf{I}}                       
\newcommand{\Qv}{\mathbf{Q}_{\mathrm{b}}}          
\newcommand{\Sb}{\mathbf{S}_{\mathrm{b}}}          
\newcommand{\SbRoot}{\mathbf{S}_{\mathrm{b},*}}    

\newcommand{\Cl}{\mathsf{C}_{\mathsf{local}}}      
\newcommand{\Cold}{\mathsf{C}_{\mathsf{old}}}      
\newcommand{\Ctwo}{\mathsf{C}_{\{2\}}}             
\newcommand{\Cc}{\mathsf{C}_c}                     
\newcommand{\Cinf}{\mathsf{C}_{\infty}}            
\newcommand{\Vc}{V_c}                              
\newcommand{\Vinf}{V_{\infty}}                     

\newcommand{\CandDir}{\mathbf{e}}                  
\newcommand{\OldSig}{\mathbf{S}_*}                 
\newcommand{\OldPriv}{\mathbf{R}}                  
\newcommand{\OldCommon}{\mathbf{w}}                
\newcommand{\Sold}{\mathbf{S}_{\mathsf{old}}}      
\newcommand{\Ky}{\mathbf{K}_{\mathrm{y}}}          
\newcommand{\Kp}{\mathbf{K}_{\mathrm{p}}}          
\newcommand{\Llam}{\mathbf{L}_{\lambda}}           
\newcommand{\CandWave}{\mathbf{X}_{\mathrm{c}}}    
\newcommand{\CandQuant}{\mathbf{X}_{\mathrm{c},\mathrm{q}}} 
\newcommand{\GaussN}{\mathbf{N}}                   
\newcommand{\GaussZ}{\mathbf{Z}}                   
\newcommand{\RawInc}{\mathbf{X}_1}                 
\newcommand{\RawCand}{\mathbf{X}_2}                
\newcommand{\PhaseRep}{\mathbf{X}_{\mathsf{rep}}}  
\newcommand{\OldJoint}{\mathbf{\Sigma}}            
\newcommand{\OldCross}{\mathbf{q}_{\mathrm{b}}}    
\newcommand{\OldCap}{\Cold}                        
\newcommand{\OldRate}{R_{\mathsf{old}}}            
\newcommand{\OldTot}{R_{\mathsf{coop}}}            
\newcommand{\Marginal}{\Vc}                        
\newcommand{\IdealMarginal}{\Vinf}                 
\newcommand{\WeakCoeff}{L}                         
\newcommand{\WireFrac}{\gamma_c}                   
\newcommand{\ReqWire}{c_{\mathsf{req}}}            
\newcommand{\StreamRate}{r_*}                      
\newcommand{\PhaseInfo}{I_{\Tcoh}}                 
\newcommand{\PhaseRate}{d_*}                       
\newcommand{\PhaseOver}{r_{\mathsf{ph}}}           
\newcommand{\LocalSplit}{P_{\mathrm{b},2}}         
\newcommand{\kT}{k_{\Tcoh}}                        
\newcommand{\NoisyOld}{\mathbf{K}_{\mathsf{local}}}
\newcommand{\SubsetSignal}{\mathbf{S}_{\mathcal{D}}} 
\newcommand{\SubsetSlack}{s_{\mathcal{D}}}         
\newcommand{\SubsetGain}{g_{\mathcal{D}}}          
\newcommand{\FullStrength}{b_{\mathsf{full}}}      

\newtheorem{theorem}{Theorem}
\newtheorem{lemma}{Lemma}

\newtheorem{proposition}{Proposition}
\theoremstyle{definition}
\newtheorem{definition}{Definition}
\newtheorem{example}{Example}
\theoremstyle{remark}
\newtheorem{remark}{Remark}

\begin{document}
\bstctlcite{IEEEexample:BSTcontrol}

\title{Finite-Rate Wired Helpers in MIMO Channels: Capacity and Incremental Rate}

\author{Jaebum~Park,~\IEEEmembership{Graduate Student Member,~IEEE,} and Robert~W.~Heath,~Jr.,~\IEEEmembership{Fellow,~IEEE}

\thanks{This material is based upon work supported in part by the National Science Foundation under Grant Nos. NSF ECCS-2414678 and CCP-2549148.}

\thanks{J. Park and R. W. Heath, Jr. are with the Department of Electrical
and Computer Engineering, University of California at San Diego, La Jolla,
CA 92093, USA (emails: \{jp261, rwheathjr\}@ucsd.edu).}

}

\maketitle

\begin{abstract}
A finite-rate digital wire limits the waveform and phase information available to a distributed antenna.
Consider a multiple-input multiple-output local station and an installed single-antenna incumbent helper serving one multi-antenna receiver.
When a second single-antenna candidate joins through its own wire under fixed budgets, its incremental wireless rate is the capacity increase.
The station and receiver know the state sequence before transmission, whereas each helper transmits solely from its wired index and codebook.
We match correlated Gaussian helper coding to a degraded-projection converse to establish exact capacity under checkable conditions called a capacity certificate.
An interior certificate solves three scalar equations under positive definite private covariance and two individual-wire inequalities, while extensions cover a binding individual-wire cut or zero helper correlation.
A noncollinear multiple-input multiple-output example has capacity strictly below its ordinary cut-set bound.
When incumbent-only capacity is less than local-only capacity plus the incumbent wire rate, a weak candidate's incremental rate scales as the square root of its strength if and only if its direction has positive signal variance at the incumbent-only optimum.
Any positive candidate wire rate retains a guaranteed fraction of the ideal square-root slope.
For wire-saturated incumbents, we find the minimum strength delivering the full wire rate.
Near alignment, the wire rate for the full ideal slope can jump under finite phase alphabets and grows by one bit per coherence block per halving of small angular separation under uniform phase.
\end{abstract}


\section{Introduction}\label{sec:introduction}

\begin{figure*}[t]
 \centering
 \includegraphics{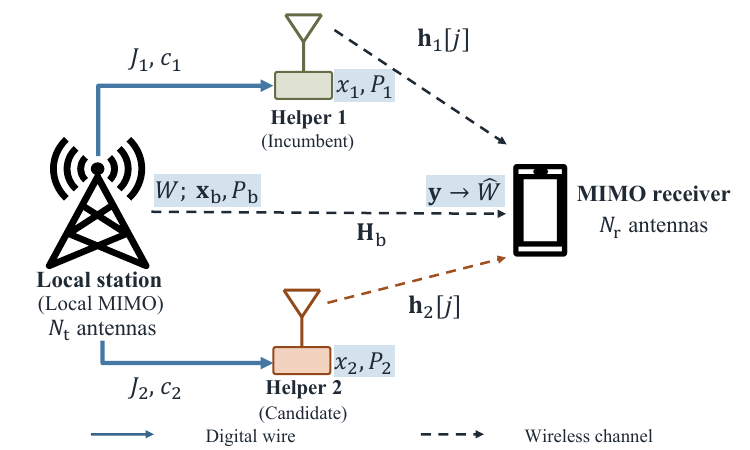}
 \caption{A local station equipped with $\Nt$ transmit antennas cooperates with incumbent helper~$1$ and candidate helper~$2$ to serve a receiver with $\Nr$ antennas, giving $\Nt+2$ transmit antennas in total.
 We evaluate the incremental wireless rate added when candidate helper~$2$ joins the local station and incumbent helper~$1$ under fixed installed powers and wire rates.
 The index $j$ labels complex wireless channel uses.
 Given message $W$ and noncausal channel-state knowledge, the local station transmits vector $\xb$ under average power $\Pb$ over the fixed local channel $\Hb$.
 Helper $i\in\{1,2\}$ receives a separate discrete index $J_i$ over a noiseless digital wire at rate $c_i$ bits per complex wireless use and maps $J_i$ through its installed codebook to scalar input $x_i$ under separate average power $P_i$.
 Each helper channel $\bh_i[j]$ equals a fixed spatial column multiplied by a unit-modulus phase factor that remains constant on each $\Tcoh$-use coherence block.
 The receiver observes $\yv$ alongside the state to form $\widehat W$.
 The positions drawn in the figure imply no alignment or orthogonality among the helper and local channel columns.}
 \label{fig:system-model}
\end{figure*}

The rate added by a second wired antenna depends on the information available through its own finite-rate wire and on the spatial signals already powered by the local station and an installed helper.
We study a multiple-input multiple-output (MIMO) local station that serves one multi-antenna receiver alongside an already installed single-antenna transmitter, called the incumbent helper, connected by a finite-rate digital wire.
A second single-antenna transmitter, called the candidate helper, receives its own wired index from the local station under a separate average-power constraint, forming a two-relay diamond network supplemented by a direct multi-antenna station-to-receiver link, as shown in \figref{fig:system-model}.
Its incremental wireless rate is the difference between the capacities with and without the candidate under the same installed power and wire budgets.
Correlating the candidate's signal with the local station and incumbent signals can raise the incremental rate, provided the two wire rates cover index dependence alongside data and phase descriptions.
We study this incremental rate at finite strength and in the weak-signal and near-alignment limits.
As formalized in \secref{sec:model} for fixed helper columns and block-constant phases, granting the state sequence to the local station and receiver before transmission leaves state acquisition free to isolate wire-delivery limits, upper-bounding causal state knowledge while coinciding with it under static phases or independent helper coding without transmitter phase knowledge.

Practical distributed arrays motivate charging helper coordination to explicit digital wire budgets.
In our earlier analysis of cellular cooperation, pilot overhead and out-of-cluster interference limited the spectral efficiency~\cite{LozanoEtAlFundamentalLimitsCooperation2013}, while iterative one-bit feedback aligned distributed transmitters only after they already shared a common message~\cite{MudumbaiEtAlDistributedTransmitBeamformingUsingFeedback2010}.
In our prior work on distributed MIMO power optimization~\cite{ParkEtAlEnergyEfficiencyOptimizationDistributedMIMO2026}, fronthaul transport power scaled with the number of active spatial streams and entered radio-unit activation, while in the uplink our two-timescale receive combiner divided a fixed fronthaul stream budget across extremely large-scale MIMO arrays~\cite{ParkHeathTwoTimescaleReceiveCombiningFronthaul2026}.
Each helper wire here must likewise supply every bit needed to form a coherent radio waveform without free helper channel measurements.

Message sharing and multivariate compression produce correlated transmit signals under finite wire budgets.
Under message sharing, the local station forwards common or private submessage indices so each helper encodes its own waveform, whereas under multivariate compression the station centrally selects correlated waveform indices across separate wires.
Prior work characterized partially cooperative discrete memoryless and Gaussian multiple-access channels with conferencing encoders~\cite{WillemsDiscreteMemorylessMultipleAccessChannel1983,BrossEtAlGaussianMACConferencingEncoders2008,BrossEtAlDirtyPaperCodingGaussian2012}, including three-user MIMO cooperation with pairwise common messages~\cite{WiggerKramerThreeUserMIMOMACsCooperation2009} and state-dependent message cooperation~\cite{PermuterEtAlMessageStateCooperationMultipleAccess2011}.
Vanishing conferencing rates yielded unbounded slope per cooperation bit at fixed channel strength~\cite{NoorzadEtAlUnboundedBenefitEncoderCooperation2018}, whereas average-error capacity remained continuous at zero cooperation~\cite{NoorzadEtAlNegligibleCooperationContrastingMaximalAverage2021}.
Prior work also characterized single-helper fronthaul downlinks with common and private messages~\cite{ZhangWillemsDownlinkCapacityCellFreeMassive2020} and applied joint message and state covering to degraded broadcast-diamond channels without relay state knowledge~\cite{LiEtAlDegradedBroadcastDiamondChannelsNoncausal2013}.
Partial decode--forward achieved the two-cut capacity of discrete memoryless and Gaussian relay channels with orthogonal components, where the sender reaches the relay over a channel orthogonal to the multiple-access channel from the sender and the relay to the receiver~\cite{ElGamalZahediCapacityClassRelayChannelsOrthogonal2005}.
In cloud radio access network (C-RAN) downlinks, multivariate Gaussian compression coordinated transmit waveforms~\cite{ParkEtAlJointPrecodingMultivariateBackhaulCompression2013}, and separate-link common and private descriptions yielded achievable regions for cooperating base stations~\cite{WangEtAlAchievabilityDownlinkCloudRadioAccess2018} and three-relay diamond networks~\cite{DikshteinEtAlBoundsCapacityMultipleAccessDiamond2022}.
Distributed decode--forward and generalized compression gave constant-gap fronthaul bounds~\cite{LimEtAlDistributedDecodeForwardRelayNetworks2017,PatilYuGeneralizedCompressionStrategyDownlinkCloud2019,GangulyEtAlCapacityRegionsCloudRadioAccess2021}, while scalable multivariate quantizers addressed multi-antenna fronthaul compression~\cite{ParkEtAlScalableMultivariateFronthaulQuantizationCellFree2025}.
None of these coding constructions supplies a matching arbitrary-encoder converse when an operating local MIMO array shares one trace-power budget between private transmission and coherent loading of two separately wired helpers.

Auxiliary-observation converses for Gaussian diamond networks bound the dependence achievable between separately described relay signals.
In a two-hop diamond network without a direct source-to-receiver radio link, the source reaches the receiver solely through finite-rate digital pipes to separate relays~\cite{TraskovKramerReliableCommunicationNetworksMultiAccess2007}.
Building on the auxiliary-noise device introduced for the Gaussian two-descriptions problem~\cite{OzarowSourceCodingProblemTwoChannels1980} and on dependence-balance bounds~\cite{HekstraWillemsDependenceBalanceBoundsSingleOutput1989}, correlation-sensitive converses identified scalar Gaussian diamond channels whose capacity lies strictly below the ordinary cut-set bound~\cite{KangEtAlGaussianMultipleAccessDiamondChannel2015}.
Auxiliary-output converses further established exact capacity for two-relay Gaussian diamond channels over ranges of bit-pipe capacities~\cite{SaeediBidokhtiKramerCapacityBoundsDiamondNetworksOrthogonal2016} and for symmetric multi-relay C-RAN downlinks in specified regimes~\cite{SaeediBidokhtiEtAlCapacityBoundsDownlinkSymmetricMultiRelay2017}.
Upper bounds that generalize the method of~\cite{SaeediBidokhtiKramerCapacityBoundsDiamondNetworksOrthogonal2016} are also available for diamond networks with multiple conferencing base stations~\cite{DikshteinEtAlBoundsCapacityMultipleAccessDiamond2022} and for finite-backhaul downlinks in which two base stations serve two single-antenna users~\cite{YangEtAlConverseResultsDownlinkMulticellProcessing2019}, while general dependence-balance bounds extended auxiliary receivers to multiterminal networks~\cite{GohariKramerDependenceBalanceCapacityBoundsMultiterminal2026}.
In our wired-helper MIMO channel, however, the local station superposes helper-aligned components on a private vector signal.
We therefore retain the full vector output at the receiver while introducing a degraded scalar projection of that output only inside the converse, covering arbitrary non-Gaussian encoders and variable per-use powers.

We establish exact capacity on a computable open family of two-helper MIMO channels with separate finite wires and separate power constraints.
At an operating point defined by the channel matrices, power limits, wire rates, and block-phase law, \thmref{thm:finite-capacity} reduces proving interior capacity to three scalar equations, positive definite private received covariance, and two individual-wire inequalities; a root passing these tests is called a qualifying root.
At a qualifying root, the achievable Gaussian covariance maximizes a weighted sum of the wireless cut and the projected converse bound over all admissible input covariances, with both bounds equal to the achieved rate.
\propref{prop:active-cut-extensions} establishes exact capacity when helper correlation vanishes or when an individual-wire cut binds together with the wireless and dependence-penalized wire-sum cuts.
These results cover complex oblique helper columns and rectangular full-row-rank local channels, yield outward-rounded interval enclosures across a full angular sweep, and prove through an exact rational witness that capacity lies strictly below the ordinary cut-set bound~\cite[Theorem~15.10.1]{CoverThomasElementsInformationTheory2006} on a noncollinear MIMO example.
The analytical contribution is the matching arbitrary-encoder converse and global maximization over admissible covariances on this MIMO family, whereas the Gaussian inner bound specializes known diamond and C-RAN constructions~\cite{TraskovKramerReliableCommunicationNetworksMultiAccess2007,SaeediBidokhtiKramerCapacityBoundsDiamondNetworksOrthogonal2016,WangEtAlAchievabilityDownlinkCloudRadioAccess2018}.

Weak-helper comparisons and near-alignment wire laws complement the finite-strength capacity certificates.
When the incumbent wire is partially used, meaning incumbent-only capacity is less than local-only capacity plus the incumbent wire rate, \propref{prop:powered-direction} shows as candidate strength $b$ vanishes at fixed wire rates that incremental rate scales as $\sqrt b$ if and only if the candidate direction has positive received signal variance at the incumbent-only optimum.
Defining the ideal amplitude coefficient as the limit of ideal unlimited-candidate incremental rate divided by $\sqrt b$, \propref{prop:wire-fraction} proves that a candidate wire of rate $c$ guarantees at least the fraction $\sqrt{1-2^{-c}}$ of any positive ideal amplitude coefficient.
For wire-saturated incumbents, \propref{prop:full-wire} determines the exact strength required to deliver every new wired bit, extending wringing~\cite{DueckStrongConverseCodingTheoremMultipleAccess1981,AhlswedeElementaryProofStrongConverseTheorem1982,SaeediBidokhtiKramerApplicationWringingLemmaMultipleAccess2014} and strong-converse quantization~\cite{FongTanProofStrongConverseTheoremGaussian2016} to separate average powers in \appref{app:wringing}.
With two powered local streams and an incumbent wire exceeding the incumbent-mode rate, \propref{prop:finite-phase-alignment} shows that the wire rate for the full ideal amplitude coefficient can jump between exact alignment and vanishing positive tilt under finite cyclic phases, while \propref{prop:continuous-phase-alignment} proves under uniform continuous phase that it grows by one bit per coherence block per halving of small angular separation and incurs a strict aligned slope deficit at every finite wire pair.
The angular constant uses the high-SNR phasor approximation~\cite{GoebelEtAlCalculationMutualInformationPartially2011}, and the aligned deficit bound matches the circular quantization exponent~\cite[Section~6.1]{RieglerEtAlLossyCompressionGeneralRandomVariables2023}.

Five technical sections develop the channel model, the finite-strength capacity certificates, the weak-helper scaling laws, and the controlled numerical comparisons.
\secref{sec:model} defines the physical channel, admissible codes, incremental rate, and one-helper baseline capacity.
\secref{sec:capacity} proves \thmref{thm:finite-capacity}, \propref{prop:active-cut-extensions}, and the exact noncollinear cut-set gap.
\secref{sec:weak-helper} establishes powered-direction scaling, finite-wire retention, and full wire delivery, while \secref{sec:alignment} derives the near-alignment wire thresholds under finite, continuous, and general phase laws.
\secref{sec:examples} evaluates controlled antenna-value comparisons, \secref{sec:conclusion} concludes the paper, and Appendices~\ref{app:wringing} and~\ref{app:radial} prove the average-power wringing and continuous-phase radial-pinning lemmas.

We use standard complex matrix and information-theoretic notation throughout the paper.
Boldface lowercase letters $\ba$ denote column vectors and boldface uppercase letters $\Hall$ denote matrices or random block vectors, which have $n$ entries in \secref{sec:weak-helper} and $\Tcoh$ entries in \secref{sec:alignment} and \appref{app:radial}, with transpose $\Hall\Trans$, conjugate transpose $\Hall^*$, Moore--Penrose pseudoinverse $\Hall^\dagger$, trace $\tr\Hall$, determinant $\det\Hall$, and Euclidean norm $\|\ba\|$.
An italic uppercase letter such as $W$, $J_i$, or $U$ denotes a scalar random variable or deterministic function and bears no relation to the boldface matrix sharing the same letter, while a superscript $n$ denotes an $n$-use sequence such as $A_i^n=(A_i[1],\ldots,A_i[n])$.
The relations $\bQ\succeq\mathbf 0$ and $\bQ\succ\mathbf 0$ denote Hermitian positive semidefiniteness and positive definiteness, $\Id$ denotes the identity matrix, $[x]_+$ denotes $\max\{x,0\}$, $\ii$ denotes $\sqrt{-1}$, and $\psi$ denotes the digamma function.
Logarithms have base two unless written as $\ln$, entropy is $H(\cdot)$, differential entropy is $h(\cdot)$, mutual information is $I(\cdot\,;\cdot)$, and expectations are $\EE[\cdot]$.
\section{Channel and incremental rate}\label{sec:model}

The physical model pairs a multi-antenna local station with two separately wired single-antenna helpers and a multi-antenna receiver.
In this section, we specify the encoder information sets, blocklength-$n$ mappings, and separate power and wire constraints, and define the reoptimized incremental-rate comparisons and one-helper baseline evaluated in later sections.

\subsection{Separate indices and physical channels}

The local station and receiver know the state noncausally before index delivery, while helpers use only their own indices and codebooks.
In \figref{fig:system-model}, a local station with $\Nt$ transmit antennas sends one message $W$ to a receiver with $\Nr$ antennas, assisted by two single-antenna helpers so that $\Nt+2$ transmit antennas radiate in total.
Helper $1$ and helper $2$ obtain separate discrete indices $J_1$ and $J_2$ over noise-free digital wires of rates $c_1$ and $c_2$ bits per complex wireless channel use.
Physically, the block phase $\phi_i$ models helper $i$'s local-oscillator and propagation phase offset relative to the synchronized local array on each coherence block, treated as independent across blocks under block fading or block-resynchronized multicarrier transmission.
Because a transmit-only helper has no local pilot receiver, any phase compensation performed at that helper must be conveyed through its wired index.
Granting the full state sequence $\Phi^n$ ahead of transmission to the local station and the receiver is an idealization that leaves state acquisition free and isolates the finite wire rate required to deliver message, waveform, and phase descriptions, upper-bounding causal state knowledge while coinciding with it under static phases or independent helper coding without transmitter phase knowledge.
Over a code block of $n$ wireless channel uses, wire $i$ conveys at most $nc_i$ bits and selects $J_i$ from an index alphabet of size at most $2^{nc_i}$.
The nodes may use randomized codes: the local station, helper~$i$, and the receiver hold random variables $\Omega_0$, $\Omega_i$, and $\Omega_{\mathrm r}$, which may be common to several nodes or local to one and are independent of the message, the state, and the receiver noise.

\begin{definition}[Physical channel and admissible codes]\label{def:physical-channel}
We consider a narrowband, frequency-flat channel with synchronized symbol timing and carrier frequencies, which also models one subcarrier of a multicarrier system during one symbol.
Each helper has a fixed spatial column and a scalar phase that remains constant within each coherence block of $\Tcoh$ complex uses.
For $m_{\mathsf{blk}}$ complete coherence blocks, the code blocklength is $n=m_{\mathsf{blk}}\Tcoh$.
Let $\Hb\in\CC^{\Nr\times\Nt}$ be the fixed full-row-rank local channel matrix ($\Nt\ge\Nr$), let $\bh_i\in\CC^{\Nr}$ be helper $i$'s fixed nonzero spatial column, and let $\phi_i[j]\in[-\pi,\pi)$ be its phase at use $j\in\{1,\dots,n\}$, constant on each $\Tcoh$-use block.
The block phase states are independent and identically distributed (IID) across blocks and independent of the message and receiver noise, with $\Phi^n=(\phi_1^n,\phi_2^n)$ denoting the full state sequence and instantaneous helper column $\bh_i[j]=e^{\ii\phi_i[j]}\bh_i$.

At rate $R\ge0$, the message $W$ is uniform on $\mathcal W_n=\{1,\dots,\lceil 2^{nR}\rceil\}$, and wire $i$ has index alphabet $\mathcal B_{i,n}=\{1,\dots,\lfloor 2^{nc_i}\rfloor\}$.
Given assigned seed realizations $\Omega_0$, $\Omega_1$, $\Omega_2$, and $\Omega_{\mathrm r}$ taking values in $\mathcal S_0$, $\mathcal S_1$, $\mathcal S_2$, and $\mathcal S_{\mathrm r}$, a length-$n$ code consists of a station index map $f_i^{(n)}$ for each wire, a station waveform map $f_{\mathrm b}^{(n)}$, a helper encoder $g_i^{(n)}$ for each helper, and a decoder $\hat w^{(n)}$, which produce
\begin{align}
 J_i&=f_i^{(n)}(W,\Phi^n,\Omega_0)\in\mathcal B_{i,n},
 &\xb^n&=f_{\mathrm b}^{(n)}(W,\Phi^n,\Omega_0)\in\CC^{\Nt\times n},
 \label{eq:code-station}\\
 x_i^n&=g_i^{(n)}(J_i,\Omega_i)\in\CC^n,
 &\widehat W&=\hat w^{(n)}(\yv^n,\Phi^n,\Omega_{\mathrm r})\in\mathcal W_n.
 \label{eq:code-helper-decoder}
\end{align}
Let $\bz[j]\sim\mathcal{CN}(\mathbf 0,\Id_{\Nr})$ be additive noise, independent across uses and independent of $W$, $\Phi^n$, and the seeds.
At use $j$, the receiver observes
\begin{align}
 \yv[j]&=\Hb\xb[j]+\bh_1[j]x_1[j]+\bh_2[j]x_2[j]+\bz[j].
 \label{eq:physical-channel}
\end{align}
The local station has total average power constraint $\Pb>0$, while helper $i$ has separate average power constraint $P_i>0$:
\begin{align}
 \frac1n\sum_{j=1}^n\EE\|\xb[j]\|^2&\le\Pb,
 &\frac1n\sum_{j=1}^n\EE|x_i[j]|^2&\le P_i,\quad i=1,2,
 \label{eq:node-powers}
\end{align}
where expectations average over $W$, $\Phi^n$, and the seeds.

An operating point consists of the channel triple $(\Hb,\bh_1,\bh_2)$, power budgets $(\Pb,P_1,P_2)$, wire rates $(c_1,c_2)$, coherence length $\Tcoh$, and single-block phase distribution.
All rates are measured in bits per complex wireless use.
A rate $R$ is achievable if there exists a sequence of admissible length-$n$ codes satisfying \eqref{eq:node-powers} with $\lim_{n\to\infty}\Pr(\widehat W\ne W)=0$, and operational capacity is the supremum of achievable rates at fixed $(\Pb,P_1,P_2,c_1,c_2,\Tcoh)$.
\end{definition}

\subsection{Comparisons with a candidate}

The candidate's incremental rate is the difference between the optimized capacities with and without that antenna.
Helper~$1$ is the incumbent and helper~$2$ is the candidate.
We refer to the incumbent-only baseline without helper~$2$ as the old installation.
Removing the candidate leaves the local station and incumbent powers and the incumbent wire unchanged, while the station waveform, incumbent instructions, and decoder are reoptimized separately in each installation.
\begin{definition}[Incremental and ideal rates]\label{def:incremental-rates}
To separate received channel strength from transmit power, let $\bg_i$ denote the power-scaled helper column, let $b$ denote the candidate's received strength, and let $\CandDir$ denote its unit receive direction:
\begin{align}
 \bg_i&=\sqrt{P_i}\bh_i,
 &\bg_2&=\sqrt b\,\CandDir,
 &\|\CandDir\|&=1.
 \label{eq:normalized-columns}
\end{align}
The weak-helper limit takes $b\downarrow0$ by attenuating the candidate's channel norm at fixed transmit power cap $P_2$ and fixed wire rates.
The capacity of the local channel alone, with both helpers silent, is
\begin{align}
 \Cl&=\max_{\Qv\succeq\mathbf 0:\,\tr\Qv\le\Pb}\log_2\det(\Id+\Hb\Qv\Hb^*).
 \label{eq:local-capacity}
\end{align}
Write $c=c_2$ for the candidate wire rate when unambiguous, $\Cold$ for the capacity of the old installation with the incumbent alone, $\Cc(b)$ for the two-helper capacity at candidate strength $b$, and $\Cinf(b)$ for the ideal-wire benchmark capacity in which only the candidate receives unlimited message and state information while the incumbent retains its finite wire $c_1$ and original encoder domain.
The finite-wire and ideal incremental rates are
\begin{align}
 \Vc(b)&=\Cc(b)-\Cold,
 &\Vinf(b)&=\Cinf(b)-\Cold.\label{eq:marginal-gain}
\end{align}
\end{definition}

\begin{definition}[Installed signal covariance and one-helper capacity]\label{def:old-covariance}
Using unit-variance normalized helper inputs and the power-scaled incumbent column $\bg_1$ from~\eqref{eq:normalized-columns}, let $\Qv$ denote the local transmit covariance, $\OldCross$ the local--incumbent cross-covariance vector, and $\OldJoint$ their joint covariance:
\begin{align}
 \OldJoint&=\begin{bmatrix}\Qv&\OldCross\\\OldCross^*&1\end{bmatrix}\succeq\mathbf 0,
 \qquad \tr\Qv\le\Pb.\label{eq:old-joint-covariance}
\end{align}
Define the incumbent-conditioned private received covariance $\OldPriv$, the coherent received vector $\OldCommon$, the total received signal covariance $\Sold$, and the two one-helper cut functionals $f_0$ and $f_1$ by
\begin{align}
 \OldPriv&=\Hb(\Qv-\OldCross\OldCross^*)\Hb^*,\qquad
 \OldCommon=\bg_1+\Hb\OldCross,\label{eq:old-private-common}\\
 \Sold&=\OldPriv+\OldCommon\OldCommon^*,\label{eq:old-signal-covariance}\\
 f_0(\OldJoint)&=\log_2\det(\Id+\Sold),\label{eq:old-wireless-cut}\\
 f_1(\OldJoint)&=c_1+\log_2\det(\Id+\OldPriv),\label{eq:old-two-cuts}\\
 \OldCap&=\max_{\OldJoint}\min\{f_0(\OldJoint),f_1(\OldJoint)\}.
 \label{eq:old-one-helper-capacity}
\end{align}
Partial incumbent wire use means $\OldCap<\Cl+c_1$, an operational condition that allows equality of the two cuts in \eqref{eq:old-one-helper-capacity} without requiring unused wire entropy.
\end{definition}

\begin{lemma}[Vector one-helper capacity]\label{lem:one-helper-capacity}
Under \defref{def:old-covariance}, the incumbent-only operational capacity equals $\OldCap$ in~\eqref{eq:old-one-helper-capacity}, extending discrete memoryless and scalar Gaussian one-way conferencing capacity~\cite[Theorem~1]{WillemsDiscreteMemorylessMultipleAccessChannel1983},~\cite[Theorem~1]{BrossEtAlGaussianMACConferencingEncoders2008},~\cite{BrossEtAlDirtyPaperCodingGaussian2012},~\cite[Theorem~1]{ZhangWillemsDownlinkCapacityCellFreeMassive2020} to a vector local transmitter, separate node powers, and block-coherent helper phases.
\end{lemma}
\begin{proof}
For the converse, Fano's inequality without revealing the incumbent index bounds normalized rate by the wireless cut $f_0$ at the time- and state-averaged feasible covariance.
Revealing $J_1$ bounds normalized rate by the wire cut $f_1$ at the same pooled covariance after scaling any unsaturated incumbent variance to unity.
For achievability at an optimizer $\OldJoint$, helper~$1$ transmits raw IID Gaussian codewords from its installed codebook while the local station rotates its coherent superposition $\OldCross\,x_1[j]/\sqrt{P_1}$ by the known block phase $e^{\ii\phi_1[j]}$ and the receiver removes that phase before decoding.
Splitting the message into a common submessage sent over wire~$1$ and decoded first, paired with an independent private local Gaussian codeword of covariance $\Qv-\OldCross\OldCross^*$ at rate $\log_2\det(\Id+\OldPriv)$, achieves~\eqref{eq:old-one-helper-capacity} at common rate
\begin{align}
 R_{\mathrm c}&=\min\!\left\{c_1,\,\log_2\frac{\det(\Id+\Sold)}{\det(\Id+\OldPriv)}\right\}.
 \label{eq:one-helper-common-rate}
\end{align}
\end{proof}

The scalar Gaussian relay channel with orthogonal components has a capacity of the same two-cut form under separate sender and relay power constraints~\cite{ElGamalZahediCapacityClassRelayChannelsOrthogonal2005}, whereas \lemref{lem:one-helper-capacity} incorporates a vector local channel, a noiseless digital wire, and block phases known to the station and the receiver.
A weak candidate can reinforce an incumbent's active stream even when the same direction is unused by the local station alone.
In \exref{ex:binary-weak} of \secref{sec:examples}, the local channel has two nonzero singular values, yet local-only water filling powers just the stronger mode until the incumbent activates the second mode.
The incremental rates of \exref{ex:binary-weak} are exact for $0\le b\le1/64$.
As $b\downarrow0$, a candidate parallel to the incumbent adds rate of order $\sqrt b$, whereas the same candidate without the incumbent adds rate of order $b$.
Both comparisons hold the candidate's transmit power cap and one-bit wire fixed while reoptimizing the local power split and waveforms in each installation.
\section{Capacity with two separately wired helpers}\label{sec:capacity}

Exact finite-strength capacity follows when correlated Gaussian helper transmission maximizes a weighted sum of the wireless cut and a projected converse bound over all admissible input covariances.
In this section, we state the three-equation capacity theorem in cost-weighted coordinates, prove it using a four-term Gaussian inner bound and degraded scalar-projection converse, derive its active-singleton and independent-helper extensions, and verify an exact noncollinear example and directional sweep.

\subsection{A checkable capacity statement}

At a qualifying root, three scalar equations, positivity of the private covariance, and two individual-wire tests are sufficient to establish the operational capacity.
The local station divides its budget between a private vector waveform and helper-coordinated components; we weight the receive space by the inverse gain of the local MIMO channel to measure both in units of minimum local transmit power.
Three scalar equations enforce the local power budget, equate the wireless rate to the penalized wire-sum rate, and impose correlation stationarity.
A triple $(\rho,m,\nu)$ with $0<\rho<1$ and $m,\nu>0$ solving the three scalar equations and satisfying private-covariance positivity and both individual-wire inequalities is called a qualifying root, and the three equations, positivity condition, and two inequalities form the capacity certificate of \thmref{thm:finite-capacity}.

\begin{definition}[Cost-weighted covariance construction]\label{def:cost-weighted}
Let $\bW$ denote the positive definite receive-space power-cost matrix induced by the full-row-rank local channel $\Hb$.
After fixed phase rotations of the helper codebooks absorbed into the power-scaled columns, choose a unitary receive-basis change $\bJ$ so that the two transformed helper columns $\bu_1$ and $\bu_2$ are real and have a real nonnegative inner product:
\begin{align}
 \bW&=(\Hb\Hb^*)^{-1},
 &\bW'&=\bJ\bW\bJ^*,
 &\bu_i&=\bJ\bW^{1/2}\bg_i.
 \label{eq:cost-weighting}
\end{align}
In these transformed coordinates the additive receiver noise has covariance $\bW'$, and any local received signal vector has minimum transmit power equal to its squared Euclidean norm.
For positive scalars $m$ and $\nu$ and real correlation $0<\rho<1$, define the helper correlation matrix $\bC_\rho$, the real helper-column matrix $\bU$, and the helper received covariance $\bD$ by
\begin{align}
 \bC_\rho&=\begin{bmatrix}1&\rho\\\rho&1\end{bmatrix},
 &\bU&=[\bu_1\ \bu_2],
 &\bD&=\bU\bC_\rho\bU^*.
 \label{eq:modal-helper-covariance}
\end{align}
For each nonnegative eigenvalue $\sigma$ of $\bD$, let $t(\sigma)$ be the unique positive root of the quadratic modal-loading equation
\begin{align}
 t(\sigma)\bigl[1+\nu\{1+t(\sigma)\}\sigma\bigr]&=m,\label{eq:modal-scalar-equation}\\
 t(\sigma)&=\frac{2m}{1+\nu\sigma+\sqrt{(1+\nu\sigma)^2+4\nu\sigma m}},
 \label{eq:modal-scalar-root}
\end{align}
which gives $m$ at zero eigenvalue, and let $\bT$ share the eigenvectors of $\bD$ with corresponding eigenvalues $t(\sigma)$.
Define the conditional and total received covariances $\bK$ and $\bV$ in cost-weighted coordinates and the proposed wireless rate $R_*$ by
\begin{align}
 \bK&=\frac{\Id+\bT}{\nu},
 &\bV&=\bK+(\Id+\bT)\bD(\Id+\bT),\label{eq:modal-output-covariances}\\
 R_*&=\log_2\frac{\det\bV}{\det\bW'}.
 \label{eq:certificate-rate}
\end{align}
\end{definition}

\begin{theorem}[Interior two-cut capacity certificate]\label{thm:finite-capacity}
Consider an operating point of the channel in \secref{sec:model} with a full-row-rank complex local matrix, two nonzero helper spatial columns, positive local and helper power budgets, and positive finite separate wire rates.
Suppose $m,\nu>0$ and $0<\rho<1$ satisfy
\begin{align}
 \tr(\bK-\bW'+\bT\bD\bT)&=\Pb,\label{eq:certificate-power}\\
 \frac{\det\bV}{\det\bK}&=2^{c_1+c_2}(1-\rho^2),\label{eq:certificate-wire-sum}\\
 \nu\bu_1^*\bT\bu_2&=\frac{\rho}{1-\rho^2},
 \label{eq:certificate-correlation}
\end{align}
together with positive definite private local covariance in cost-weighted receive coordinates,
\begin{align}
 \bK-\bW'&\succ\mathbf 0,\label{eq:certificate-private}
\end{align}
and both individual-wire inequalities for $i=1,2$:
\begin{align}
 R_*&\le c_i+\log_2\frac{
 \det\!\left[\bK+(1-\rho^2)(\Id+\bT)\bu_{3-i}\bu_{3-i}^*(\Id+\bT)\right]
 }{\det\bW'}.
 \label{eq:certificate-singletons}
\end{align}
Then the operational capacity equals $R_*$.
\end{theorem}

Our capacity theorem covers complex oblique helper columns and rectangular local channels with more transmit than receive antennas.
It determines operational capacity at any qualifying root under the separate power constraints in \eqref{eq:node-powers} and the separate wire rates $c_1$ and $c_2$.
In the proof, \lemref{lem:gaussian-inner} constructs the achievable correlated Gaussian helper code with private local superposition, \lemref{lem:projected-converse} bounds arbitrary encoders through a degraded scalar projection, and \lemref{lem:global-support} proves global affine upper support at the root.

Failed positivity or individual-wire tests place an operating point outside the certificate.
We leave the existence and uniqueness of a qualifying root for arbitrary budgets open.
When one individual-wire cut binds alongside the wireless and penalized wire-sum cuts, or when helper correlation vanishes at zero, \propref{prop:active-cut-extensions} in \secref{sec:converse} provides the corresponding capacity certificates.

\begin{remark}[Open-neighborhood persistence]\label{rem:neighborhood-and-diamond}
Whenever the nonzero eigenvalues of $\bD$ are distinct, the modal loading matrix varies real-analytically with the three positive root parameters.
Suppose that at a qualifying root the three-by-three Jacobian of \eqref{eq:certificate-power}--\eqref{eq:certificate-correlation} is nonsingular and the inequalities in \eqref{eq:certificate-singletons} hold strictly.
The Implicit Function Theorem and openness of \eqref{eq:certificate-private} then guarantee an open neighborhood of complex channel matrices, power budgets, and wire rates on which \thmref{thm:finite-capacity} establishes exact capacity.
The example of \tabref{tab:exact-certificate} satisfies both conditions, with exact rational Jacobian determinant $-6{,}045{,}651/915{,}200$.
\end{remark}

\begin{remark}[Zero-local-power limit]\label{rem:zero-local-power}
Consider a single receive antenna with unit cost weight and vanishing local power $\Pb\downarrow0$.
The matrix $\bD$ then reduces to its single eigenvalue $\sigma$, the loading $\bT$ to $t(\sigma)$, and $\bK$ to $[1+t(\sigma)]/\nu$.
Strict private positivity $[1+t(\sigma)]/\nu>1$ and power balance \eqref{eq:certificate-power} imply
\begin{align}
 0<t(\sigma)&<\sqrt{\Pb/\sigma}\to0,\label{eq:zero-local-power-loading}\\
 \frac{\rho}{1-\rho^2}&=\nu\,\bu_1^*\bu_2\,t(\sigma)=O(\sqrt{\Pb})\to0.
 \label{eq:zero-local-power-scaling}
\end{align}
Thus the interior local-loading regime with positive local power is disjoint from the zero-local-power scalar Gaussian diamond capacity regime of~\cite[Theorem~3]{KangEtAlGaussianMultipleAccessDiamondChannel2015}, where coherent local loading is absent and positive helper correlation is determined on the boundary by equating the wireless and penalized wire-sum cuts.
Instead, the two converses meet directly in \lemref{lem:projected-converse} upon setting $\Nr=1$ and $\Pb=0$, which reduces the transverse determinant, conditional error covariance, and degraded conditional variance to unity and recovers the asymmetric two-relay auxiliary-output converse of~\cite[Theorem~1]{KangEtAlGaussianMultipleAccessDiamondChannel2015} and~\cite[Section~V]{SaeediBidokhtiKramerCapacityBoundsDiamondNetworksOrthogonal2016}.
\end{remark}

\subsection{Gaussian transmission under separate wires}

Separate Gaussian codebooks require a dependence penalty when the station selects correlated helper waveforms.
Let the effective helper input $A_i$ absorb the physical block phase so that the effective spatial matrix $\Hall$ is time-invariant, while the local station uses the known phase sequence during index selection and each helper transmits from its unrotated installed codebook.

\begin{definition}[Gaussian rate expressions]\label{def:gaussian-rates}
Define the phase-compensated normalized helper symbol, the stacked input vector, and the concatenated spatial matrix by
\begin{align}
 A_i[j]&=\frac{e^{\ii\phi_i[j]}x_i[j]}{\sqrt{P_i}},
 &\xtot&=\begin{bmatrix}\xb\\A_1\\A_2\end{bmatrix},
 &\Hall&=[\Hb\ \bg_1\ \bg_2].
 \label{eq:effective-inputs}
\end{align}
Let $\mathcal Q$ denote the compact convex set of Hermitian positive semidefinite pooled input second-moment matrices $\bQ$ whose local block satisfies $\tr\Qv\le\Pb$ and whose two helper diagonal entries are at most one.
For each helper subset $\mathcal J\subseteq\{1,2\}$ with coordinate selector $\bE_{\mathcal J}$, define the physical output linear-prediction error covariance by
\begin{align}
 \bK_{\mathcal J}
 &=\Id+\Hall\bQ\Hall^*
 -\Hall\bQ\bE_{\mathcal J}^*
 (\bE_{\mathcal J}\bQ\bE_{\mathcal J}^*)^\dagger
 \bE_{\mathcal J}\bQ\Hall^*,
 \label{eq:conditional-error}
\end{align}
abbreviating the four subsets by subscripts $0,1,2,12$.
When both helper variances are positive with normalized complex correlation $\rho_{\bQ}$, define the Gaussian dependence cost $\iota$, the four ordinary subset cuts $F_{\mathcal J}$, and the penalized wire-sum rate $B$ by
\begin{align}
 \iota&=-\log_2(1-|\rho_{\bQ}|^2),\label{eq:gaussian-dependence-cost}\\
 F_{\mathcal J}(\bQ)&=\sum_{i\in\mathcal J}c_i+
                 \log_2\det\bK_{\mathcal J},\label{eq:ordinary-cuts}\\
 B(\bQ)&=c_1+c_2+\log_2\det\bK_{12}-\iota.
 \label{eq:gaussian-wire-sum}
\end{align}
Minimizing $F_{\mathcal J}$ over the four helper subsets and maximizing over $\mathcal Q$ gives the ordinary four-term cut-set bound~\cite[Theorem~15.10.1]{CoverThomasElementsInformationTheory2006}.
Per-node power constraints preserve the four-term cut-set upper bound by \lemref{lem:projected-converse}, because revealing any helper index subset leaves a multiple-access cut across the unrevealed transmitters under their individual average power budgets.
The two-wire cut $F_{12}$ in \eqref{eq:ordinary-cuts} omits the index-dependence penalty $\iota$ deducted in $B$ in \eqref{eq:gaussian-wire-sum}.
Note that $\bK_{\mathcal J}$ uses physical receive coordinates, whereas $\bK$ in \defref{def:cost-weighted} uses cost-weighted coordinates.
\end{definition}

\begin{lemma}[Four-term Gaussian inner bound]\label{lem:gaussian-inner}
Let the separate wire rates be positive, and let $\bQ\in\mathcal Q$ have positive helper variances and $|\rho_{\bQ}|<1$.
If the Gaussian dependence cost $\iota$ is strictly smaller than $c_1+c_2$, then every rate $R\le R_{\mathrm{G}}(\bQ)$ is achievable, where
\begin{align}
 R_{\mathrm{G}}(\bQ)&=\min\{F_0(\bQ),F_1(\bQ),F_2(\bQ),B(\bQ)\}.
 \label{eq:gaussian-inner}
\end{align}
\end{lemma}
\begin{proof}
Decompose the local Gaussian input into its linear regression on the two normalized helpers plus an independent private Gaussian innovation.
Once both helper codewords are decoded, the private local message achieves rate $R_{\mathrm{p}}$, while during helper decoding that private innovation acts as additive Gaussian noise:
\begin{align}
 R_{\mathrm{p}}&=\log_2\det\bK_{12},\label{eq:inner-private-cost}\\
 I_{12}&=F_0(\bQ)-R_{\mathrm{p}},
 &I_i&=\log_2\det\bK_{3-i}-R_{\mathrm{p}},
 \label{eq:inner-mutual-informations}
\end{align}
where $I_{12}$ is the mutual information between the output and the two helper symbols and $I_i$ is the mutual information between the output and helper~$i$ given the other helper, both with the private innovation treated as Gaussian noise.
Assign helper $i$ an independent submessage bin rate $r_i$ and a covering redundancy rate $\tau_i$.

By the zero-conferencing, constant-common-auxiliary specialization of the two-relay diamond and cloud radio access multivariate-covering region~\cite[Theorem~1]{TraskovKramerReliableCommunicationNetworksMultiAccess2007}, \cite[Theorem~1]{SaeediBidokhtiKramerCapacityBoundsDiamondNetworksOrthogonal2016}, \cite[Corollary~5]{WangEtAlAchievabilityDownlinkCloudRadioAccess2018}, \cite[Lemma~1]{DikshteinEtAlBoundsCapacityMultipleAccessDiamond2022}, independent marginal Gaussian helper codebooks succeed whenever
\begin{align}
 \tau_1+\tau_2&>\iota,
 &r_i+\tau_i&\le c_i,\label{eq:inner-covering}\\
 r_i+\tau_i&<\iota+I_i,
 &\sum_{i=1}^2(r_i+\tau_i)&<\iota+I_{12}.
 \label{eq:inner-packing}
\end{align}
After decoding both helper submessages, the receiver reproduces the local station's deterministic pair-selection rule, subtracts both helper waveforms and their coherent local component, and decodes the private local message.
Eliminating the redundancy rates as their sum approaches $\iota$ yields
\begin{align}
 r_1+r_2&\le
 \min\{I_{12},\,c_1+c_2-\iota,\,c_1+I_2,\,c_2+I_1\},
 \label{eq:inner-elimination}
\end{align}
since $\iota+I_1+I_2-I_{12}$ equals the nonnegative conditional helper mutual information given the output.
Adding $R_{\mathrm{p}}$ proves \eqref{eq:gaussian-inner} for static phases.

Under block-varying phases, the local station forms virtual selection codebooks by rotating each symbol of helper $i$'s installed marginal Gaussian codebook by the known physical phase factor.
Circular symmetry preserves the independent standard Gaussian ensemble distribution of each rotated codebook, so the static covering and packing error bounds hold conditionally for every state sequence while each helper transmits its unrotated installed codeword from its wired index and the wireless channel applies the phase rotation over the air.
Incorporating arbitrarily small rate and power backoffs, reserving zero waveforms for atypical covering or energy events across the three separate power constraints \eqref{eq:node-powers}, and averaging over the random ensemble supplies deterministic installed codebooks achieving \eqref{eq:gaussian-inner}.
\end{proof}

\subsection{Converse for arbitrary encoders}\label{sec:converse}

We reveal both indices to bound the wireless message rate by their sum rate minus helper dependence plus the residual local information.
Let $S$ collect the full state sequence and all installed seeds, which a genie-aided decoder may observe without reducing achievable rate.
Conditioned on $S$, each effective helper sequence is a deterministic function of its own wired index.
Data processing thus bounds the mutual information between the helper waveforms by the mutual information between their indices.
Fano's inequality then gives a vanishing sequence $\epsilon_n$ such that
\begin{align}
 n(R-\epsilon_n)
 &\le H(J_1,J_2\mid S)+I(W\msep\yv^n\mid J_1,J_2,S)\notag\\
 &\le n(c_1+c_2)-I(A_1^n\msep A_2^n\mid S)\notag\\
 &\quad+h(\yv^n\mid A_1^n,A_2^n,S)-h(\bz^n).
 \label{eq:block-wire-dependence}
\end{align}

A noisy scalar projection of the receiver output bounds the dependence penalty while retaining the full physical output in the decoder.
Our construction adapts the auxiliary-noise device of~\cite{OzarowSourceCodingProblemTwoChannels1980} from scalar and multi-relay diamond networks~\cite{KangEtAlGaussianMultipleAccessDiamondChannel2015,SaeediBidokhtiKramerCapacityBoundsDiamondNetworksOrthogonal2016,SaeediBidokhtiEtAlCapacityBoundsDownlinkSymmetricMultiRelay2017} to a vector receiver with an operating local array.
Unlike multi-transmitter conferencing with independent pairwise messages~\cite{BrossEtAlGaussianMACConferencingEncoders2008,BrossEtAlDirtyPaperCodingGaussian2012,WiggerKramerThreeUserMIMOMACsCooperation2009}, centralized encoding of a single message prevents Markovian helper factorization without an auxiliary variable.

\begin{definition}[Scalar auxiliary and prediction errors]\label{def:scalar-auxiliary}
Fix a unit vector $\bv\in\CC^{\Nr}$ and a degradation scalar $0<k<1$, and let $Z'$ be independent unit-variance proper complex Gaussian noise.
Define the degraded scalar auxiliary observation
\begin{align}
 U&=\sqrt{k}\,\bv^*\yv+\sqrt{1-k}\,Z'.
 \label{eq:scalar-auxiliary}
\end{align}
For each helper subset $\mathcal J$ and pooled second moment $\bQ\in\mathcal Q$, define the projected error variance $d_{\mathcal J}$, the degraded variance $D_{\mathcal J}$, and the transverse conditional output determinant $E$ by
\begin{align}
 d_{\mathcal J}&=\bv^*\bK_{\mathcal J}\bv,
 &D_{\mathcal J}&=1-k+kd_{\mathcal J},\label{eq:projection-errors}\\
 E&=\frac{\det\bK_0}{d_0}.\label{eq:transverse-determinant}
\end{align}
Completing $\bv$ to a unitary basis of $\CC^{\Nr}$ identifies $E$ by the Schur complement identity as the determinant of the transverse receive coordinates linearly predicted from $\bv^*\yv$, with $E=1$ when $\Nr=1$.
\end{definition}

\begin{lemma}[Projected arbitrary-encoder converse]\label{lem:projected-converse}
For every achievable rate $R$, there exists a pooled second moment $\bQ\in\mathcal Q$ satisfying all four ordinary cuts $R\le F_{\mathcal J}(\bQ)$ and, for every unit vector $\bv$ and scalar $0<k<1$,
\begin{align}
 R&\le G(R,\bQ),\label{eq:projected-converse}\\
 G(R,\bQ)
 &=c_1+c_2+\log_2\frac{\det\bK_{12}}{D_{12}}
       +\log_2 D_1+\log_2 D_2\notag\\
 &\quad-\log_2(1-k+k2^R/E).
 \label{eq:projected-functional}
\end{align}
For fixed $\bv$ and $k$, the functional $G$ is jointly concave in $R$ and $\bQ$, nonincreasing in $R$, and nondecreasing in $\bQ$ with respect to the positive semidefinite order.
\end{lemma}
\begin{proof}
Nonnegativity of $I(A_1^n\msep A_2^n\mid U^n,S)$ together with the Markov chain from the helpers through $(\yv^n,S)$ to $U^n$ bounds the negative dependence term in \eqref{eq:block-wire-dependence} by
\begin{align}
 -I(A_1^n\msep A_2^n\mid S)
 &\le h(U^n\mid A_1^n,S)+h(U^n\mid A_2^n,S)\notag\\
 &\quad-h(U^n\mid S)-h(U^n\mid A_1^n,A_2^n,S).
 \label{eq:dependence-identity}
\end{align}
Let $\bQ_n\in\mathcal Q$ denote the uncentered input second moment of the blocklength-$n$ code averaged uniformly across uses, messages, states, and seeds.
Fitting linear predictors to $\bQ_n$ and applying the Gaussian maximum-entropy bound coordinatewise with Jensen's inequality gives
\begin{align}
 h(U^n\mid A_i^n,S)&\le n\log_2(\pi eD_i),\quad i=1,2.
 \label{eq:positive-scalar-entropies}
\end{align}
Conditioned on both helpers, linear prediction of $\yv$ from the helpers and $U$ under $\bQ_n$ yields error covariance
\begin{align}
 \bK_{12}-\frac{k\bK_{12}\bv\bv^*\bK_{12}}{D_{12}},
 \label{eq:joint-prediction-error}
\end{align}
whose determinant equals $(1-k)\det\bK_{12}/D_{12}$.
Because the conditional Gaussian entropy $h(U^n\mid\yv^n,A_1^n,A_2^n,S)$ equals $n\log_2(\pi e(1-k))$, the chain rule bounds the conditional entropy difference by
\begin{align}
 &h(\yv^n\mid A_1^n,A_2^n,S)
       -h(U^n\mid A_1^n,A_2^n,S)\notag\\
 &\qquad\le n(\Nr-1)\log_2(\pi e)
                   +n\log_2\frac{\det\bK_{12}}{D_{12}}.
 \label{eq:entropy-difference}
\end{align}

To lower-bound $h(U^n\mid S)$ while retaining all $\Nr$ receive antennas, Fano's inequality on the vector output gives
\begin{align}
 h(\yv^n\mid S)&\ge n(R-\epsilon_n)+n\Nr\log_2(\pi e).
 \label{eq:full-output-entropy}
\end{align}
Completing $\bv$ to a unitary receive basis and linearly predicting the remaining $\Nr-1$ coordinates from $\bv^*\yv$ bounds their conditional entropy by $n[(\Nr-1)\log_2(\pi e)+\log_2 E]$, which subtracts from \eqref{eq:full-output-entropy} to lower-bound $h(\bv^*\yv^n\mid S)$.
Applying the $2n$-real-dimensional entropy-power inequality to $U^n$ conditionally on each realization of $S$ and averaging through convexity of the log-sum-exponential map yields
\begin{align}
 \frac1n h(U^n\mid S)
 &\ge\log_2(\pi e)+\log_2(1-k+k2^{R-\epsilon_n}/E).
 \label{eq:projected-epi}
\end{align}
This step extends~\cite[Section~V]{SaeediBidokhtiKramerCapacityBoundsDiamondNetworksOrthogonal2016} to vector outputs with transverse determinant $E$.
Substituting \eqref{eq:dependence-identity}, \eqref{eq:positive-scalar-entropies}, \eqref{eq:entropy-difference}, and \eqref{eq:projected-epi} into \eqref{eq:block-wire-dependence} cancels every $\log_2(\pi e)$ constant.
Extracting a convergent subsequence of $\bQ_n$ in the compact set $\mathcal Q$ and fixing linear predictors at the limit matrix before passing to the blocklength limit avoids pseudoinverse discontinuities at rank changes and establishes $R\le G(R,\bQ)$ alongside all four ordinary cuts.

Finally, for any fixed linear predictor, its error covariance is affine and positive-semidefinite nondecreasing in $\bQ$.
Taking the infimum over predictors shows that $\bK_{\mathcal J}$, $D_i$, and \eqref{eq:joint-prediction-error} are matrix-concave and nondecreasing, so $\log_2 D_i$, $\log_2(\det\bK_{12}/D_{12})$, and $\log_2 E$ are concave on $\mathcal Q$.
Composing the concave decreasing map $x\mapsto-\log_2(1-k+k2^x)$ with the convex difference $R-\log_2 E$ proves joint concavity and monotonicity of $G$.
\end{proof}

The projected converse of \lemref{lem:projected-converse} applies to non-Gaussian signals and to powers that vary across messages, states, and channel uses.
Its linear-prediction and maximum-entropy bounds require neither circularly symmetric inputs nor independent uses, while compactness of $\mathcal Q$ under \eqref{eq:node-powers} supplies a single pooled matrix $\bQ$ satisfying all five upper bounds simultaneously.

At a qualifying root, stationarity in the local power and the helper correlation yields a scalar projection whose degradation scalar lies strictly between zero and one and whose support inequality places a positive weight on the wireless cut $F_0$.
\begin{lemma}[Global upper support at a qualifying root]\label{lem:global-support}
Let $\bQ_*\in\mathcal Q$ be the Gaussian covariance induced by a qualifying root of \thmref{thm:finite-capacity}, with unit helper variances.
Define the output--helper covariance vectors $\bq_i$ and maximum normalized projection product $\ell$ by
\begin{align}
 \bq_i&=\EE[\yv A_i^*],\qquad i=1,2,\label{eq:output-helper-covariances}\\
 \ell
 &=\max_{\bv\ne\mathbf0}
 \frac{\operatorname{Re}\{(\bv^*\bq_1)(\bq_2^*\bv)\}}
      {\bv^*\bK_0(\bQ_*)\bv}.
 \label{eq:normalized-projection-product}
\end{align}
Then
\begin{align}
 \ell&>\rho,
 &m\ell&>\rho.\label{eq:two-projection-inequalities}
\end{align}
Consequently, choose a maximizing unit direction $\bv$ and set
\begin{align}
 \beta&=\frac\rho\ell\in(0,\min\{1,m\}),
 &k&=\frac{\beta}{\beta+d_0(1-\beta)}\in(0,1).
 \label{eq:decorrelating-degradation}
\end{align}
This choice makes the Gaussian helpers conditionally independent given $U$ at $\bQ_*$ and satisfies the global concave support inequality
\begin{align}
 (m-\beta)F_0(\bQ)+G(R_*,\bQ)&\le (m-\beta+1)R_*,\quad\forall\,\bQ\in\mathcal Q.
 \label{eq:global-support-inequality}
\end{align}
\end{lemma}
\begin{proof}
We first establish stationarity of $mF_0+B$ on the saturated-power slice in cost-weighted receive coordinates.
Factor $\bD=\bS\bS^*$ using two real columns, parameterize local coherent loading by $\Sb$ with root value $\SbRoot=\bT\bS$, and write local trace power as $\tr(\bK-\bW'+\Sb\Sb^*)$.
Using natural logarithms in the Lagrangian with trace multiplier $\nu$, differentiation with respect to $\bK$ and $\Sb$ vanishes at $\bQ_*$ because \eqref{eq:modal-scalar-equation} yields
\begin{align}
 m\bV^{-1}+\bK^{-1}&=\nu\Id,\label{eq:private-stationarity}\\
 m\bV^{-1}(\bS+\SbRoot)&=\nu\SbRoot,\label{eq:coherent-stationarity}\\
 m\bV^{-1}&=\nu\bT(\Id+\bT)^{-1}.
 \label{eq:modal-inverse}
\end{align}
Varying $\rho$ along $\Sb=\bT\bS$ while holding $\bT$ and $\bK$ fixed annihilates the local partial derivatives by \eqref{eq:private-stationarity}--\eqref{eq:coherent-stationarity}, leaving the correlation derivative $\partial_\rho\bD=\bu_1\bu_2^*+\bu_2\bu_1^*$ and yielding \eqref{eq:certificate-correlation}:
\begin{align}
 &\tr\!\left[\{m(\Id+\bT)\bV^{-1}(\Id+\bT)-\nu\bT^2\}\,\partial_\rho\bD\right]
       -\frac{2\rho}{1-\rho^2}\notag\\
 &\qquad=2\nu\bu_1^*\bT\bu_2-\frac{2\rho}{1-\rho^2}=0.
 \label{eq:correlation-stationarity}
\end{align}
Because $\bK-\bW'\succ\mathbf 0$ and $|\rho|<1$ define an open interior in the reduced $\Nr$-dimensional covariance problem where the root matrices are real in the basis of \defref{def:cost-weighted}, their real symmetric differentials pair to zero with purely imaginary Hermitian perturbations while $\bW'$ enters only as an additive trace constant.
Thus $\mathrm d_{\bQ}(mF_0+B)$ vanishes across all complex Hermitian tangent directions on the saturated-power slice.

Next we verify \eqref{eq:two-projection-inequalities}.
Set $\ba=\bu_1+\rho\bu_2$ and $\bb=\bu_2+\rho\bu_1$, so the cost-weighted output--helper covariance vectors equal $(\Id+\bT)\ba$ and $(\Id+\bT)\bb$.
For real vectors and any real symmetric $\bM\succeq\mathbf 0$, the maximum whitened projection product has the monotone variational representation
\begin{align}
 \mathcal L(\bM;\ba,\bb)
 &=\frac{\ba^*\bM\bb+
           \sqrt{(\ba^*\bM\ba)(\bb^*\bM\bb)}}{2}\notag\\
 &=\inf_{x>0}\frac14
    (\sqrt x\,\ba+\bb/\sqrt x)^*\bM
    (\sqrt x\,\ba+\bb/\sqrt x).
 \label{eq:projection-monotonicity}
\end{align}
Coordinate invariance of $\ell$ combined with \eqref{eq:modal-inverse} gives
\begin{align}
 m\ell
 &=\nu\mathcal L(\bT+\bT^2;\ba,\bb)
 \ge\nu\mathcal L(\bT;\ba,\bb)
 \ge\nu\ba^*\bT\bb\notag\\
 &=\frac{\rho(1+\rho^2)}{1-\rho^2}
   +\nu\rho(\bu_1^*\bT\bu_1+\bu_2^*\bT\bu_2)
 >\rho.
 \label{eq:positive-support-weight}
\end{align}
The first inequality in \eqref{eq:positive-support-weight} holds because $\mathcal L$ is nondecreasing in $\bM$ by \eqref{eq:projection-monotonicity} and $\bT^2\succeq\mathbf 0$.
The second inequality follows from Cauchy--Schwarz, $\sqrt{(\ba^*\bT\ba)(\bb^*\bT\bb)}\ge\ba^*\bT\bb$, inside \eqref{eq:projection-monotonicity}.
The final equality expands $\ba^*\bT\bb$ with the real symmetric matrix $\bT$ and substitutes \eqref{eq:certificate-correlation}.

To prove $\ell>\rho$ for every $m>0$, let $z=\bu_1^*\bu_2$ and $\Delta=\det(\bU^*\bU)\ge0$.
Given the full vector output, \eqref{eq:certificate-correlation} implies that the Gaussian posterior precision matrix of the two helpers at $\bQ_*$ satisfies
\begin{align}
 \bM_{\mathsf{post}}
 &=\bC_\rho^{-1}+\nu\bU^*(\Id+\bT)\bU,
 &[\bM_{\mathsf{post}}]_{12}&=\nu z.
 \label{eq:posterior-precision}
\end{align}
If $\bD$ has rank one or a repeated positive eigenvalue on the helper subspace, $\bT$ acts as a positive scalar there and \eqref{eq:certificate-correlation} implies $z>0$ directly.
Otherwise $\bD$ has distinct eigenvalues $\sigma_+>\sigma_->0$ on that subspace, and interpolating $\bT=\alpha_0\Id-\delta_0\bD$ there with $\delta_0>0$ (since $t$ decreases strictly) and $\gamma_0=\alpha_0-\delta_0\tr\bD$ yields
\begin{align}
 \bu_1^*\bT\bu_2&=\gamma_0 z-\delta_0\rho\Delta,
 &\gamma_0&=\frac{\sigma_+t(\sigma_+)-\sigma_-t(\sigma_-)}{\sigma_+-\sigma_-}>0,
 \label{eq:gram-sign}
\end{align}
because $\sigma t(\sigma)=[m-t(\sigma)]/(\nu[1+t(\sigma)])$ increases strictly with $\sigma$.
Since the left side of \eqref{eq:gram-sign} is positive and $\Delta\ge0$, we obtain $z>0$ and hence $[\bM_{\mathsf{post}}^{-1}]_{12}<0$.
Observing the full output therefore removes strictly more than $\rho$ of prior correlation, and Cauchy--Schwarz on the whitened covariance vectors implies $\ell>\rho$.

Finally, under any positive definite Gaussian law $\bQ$ with unit helper variances, let $I_{\mathrm{G}}$ denote mutual information evaluated under that law.
Direct Gaussian entropy evaluation yields the identity
\begin{align}
 G(R,\bQ)&=B(\bQ)+I_{\mathrm{G}}(A_1\msep A_2\mid U)
 +\log_2\frac{D_0}{1-k+k2^R/E}.
 \label{eq:gaussian-converse-identity}
\end{align}
At $\bQ_*$ under \eqref{eq:decorrelating-degradation}, the Gaussian posterior cross covariance given $U$ equals $\rho-\beta\ell=0$, so $I_{\mathrm{G}}(A_1\msep A_2\mid U)$ vanishes along with its first differential in $\bQ$, while $2^{R_*}=\det\bK_0=d_0 E$ makes the final logarithm vanish.
Differentiating \eqref{eq:gaussian-converse-identity} at $\bQ_*$ with $R=R_*$ held fixed gives
\begin{align}
 \mathrm d_{\bQ}G(R_*,\bQ_*)&=
 \mathrm d_{\bQ}B(\bQ_*)+\beta\,\mathrm d_{\bQ}F_0(\bQ_*),
 \label{eq:matching-derivatives}
\end{align}
so $\mathrm d_{\bQ}[(m-\beta)F_0+G(R_*,\cdot)]$ equals $\mathrm d_{\bQ}(mF_0+B)=0$ on the saturated-power slice.
Global concavity from \lemref{lem:projected-converse} bounds $(m-\beta)F_0+G(R_*,\cdot)$ by $(m-\beta+1)R_*$ on that slice, and positive-semidefinite monotonicity extends \eqref{eq:global-support-inequality} to every unsaturated $\bQ\in\mathcal Q$ by adding nonnegative diagonal power slack.
\end{proof}

\begin{proof}[Proof of \thmref{thm:finite-capacity}]
At a qualifying root, the Gaussian construction of \lemref{lem:gaussian-inner} achieves the wireless rate $R_*$.
In cost-weighted coordinates, unit-variance helpers of correlation $\rho$ paired with coherent local loading $\bT(\bu_1 A_1+\bu_2 A_2)$ and an independent private Gaussian innovation of covariance $\bK-\bW'\succ\mathbf 0$ meet the local power budget \eqref{eq:certificate-power} and induce covariances \eqref{eq:modal-output-covariances}.
Equation \eqref{eq:certificate-wire-sum} equates $F_0$ and $B$ to $R_*$, while nonzero $\bD$ ensures $\det\bV>\det\bK$ and keeps $\iota$ strictly smaller than $c_1+c_2$.
Inequalities \eqref{eq:certificate-singletons} verify that neither individual-wire cut falls short of $R_*$, completing achievability.

For the converse, projecting onto the row space of the local channel extends the converse to complex rectangular matrices with singular transmit covariance.
Define $\bL=\bJ\bW^{1/2}\Hb$, whose $\Nr$ rows are orthonormal: projecting any local waveform onto $\bL^*\bL$ preserves $\Hb\xb$ without increasing transmit power, whereas lifting a reduced vector $\bs$ through $\xb=\bL^*\bs$ realizes transmit power $\|\bs\|^2$.
The rectangular and $\Nr$-dimensional channels therefore share the same operational capacity.
If an achievable rate $R>R_*$ existed, \lemref{lem:projected-converse} would supply $\bQ\in\mathcal Q$ with $F_0(\bQ)\ge R$ and $G(R_*,\bQ)\ge G(R,\bQ)\ge R$, contradicting \lemref{lem:global-support} through \eqref{eq:global-support-inequality} because $m-\beta>0$.
\end{proof}

When an individual-wire cut binds alongside the wireless and penalized wire-sum cuts or helper correlation vanishes, companion certificates establish exact operational capacity.
\begin{proposition}[Active-singleton and independent-helper capacity certificates]\label{prop:active-cut-extensions}
Consider an operating point of the channel in \secref{sec:model} with full-row-rank $\Hb$, nonzero helper columns, and positive budgets.
\begin{enumerate}
 \item Three-cut active-singleton branch: Let $\bQ_*\in\mathcal Q$ have unit helper variances, saturated local trace $\Pb$, positive definite reduced conditional covariance $\bK_{12}(\bQ_*)\succ\Id$, real correlation $0<\rho_*<1$ in the receive basis of \defref{def:cost-weighted}, dependence cost $\iota<c_1+c_2$, and binding cuts
 \begin{align}
  F_0(\bQ_*)=F_1(\bQ_*)=B(\bQ_*)=R_*\le F_2(\bQ_*).
  \label{eq:three-cut-equality}
 \end{align}
 Suppose multipliers $m_0>0$ and $m_1\ge0$ make $m_0 F_0+m_1 F_1+B$ stationary across all Hermitian perturbations on the saturated-power slice, with nonnegative outward derivatives along the local trace and helper variance caps, and suppose $\ell$ in \eqref{eq:normalized-projection-product} satisfies $\ell>\rho_*$ and $m_0\ell>\rho_*$.
 Choosing $\bv$ and $k$ by \eqref{eq:decorrelating-degradation} with $\beta=\rho_*/\ell$ yields
 \begin{align}
  &(m_0-\beta)F_0(\bQ)+m_1 F_1(\bQ)+G(R_*,\bQ)\notag\\
  &\qquad\le(m_0-\beta+m_1+1)R_*,\quad\forall\,\bQ\in\mathcal Q,
  \label{eq:three-cut-support}
 \end{align}
 and the operational capacity equals $R_*$, with the symmetric statement when $F_2$ binds in place of $F_1$.
 \item Independent-helper boundary: Let $\Ctwo$ denote the single-helper operational capacity when helper~$1$ is silent, achieved by a Gaussian covariance inducing total physical output covariance $\bY_{\{2\}}$.
 If
 \begin{align}
  2^{c_1}&\le 1+\bg_1^*\bY_{\{2\}}^{-1}\bg_1,
  \label{eq:independent-helper-test}
 \end{align}
 then the operational capacity equals $c_1+\Ctwo$.
\end{enumerate}
\end{proposition}
\begin{proof}
By the orthonormal row-space projection $\bL=\bJ\bW^{1/2}\Hb$ used in the proof of \thmref{thm:finite-capacity}, it suffices to work in the $\Nr$-dimensional receive space.
In part~1), \lemref{lem:gaussian-inner} achieves $R_*$ at $\bQ_*$ because $\iota<c_1+c_2$ and \eqref{eq:three-cut-equality} holds.
For the converse, $F_1$ is concave and positive-semidefinite nondecreasing on $\mathcal Q$ by linear-prediction optimality, while \lemref{lem:projected-converse} establishes concavity and monotonicity of $G(R_*,\cdot)$.
Because $\beta=\rho_*/\ell\in(0,\min\{1,m_0\})$ zeros out $I_{\mathrm{G}}(A_1\msep A_2\mid U)$ and $2^{R_*}=d_0 E$ zeros out the final logarithm of \eqref{eq:gaussian-converse-identity} at $\bQ_*$, identity \eqref{eq:matching-derivatives} makes $(m_0-\beta)F_0+m_1 F_1+G(R_*,\cdot)$ stationary on the saturated-power slice with nonnegative outward power derivatives.
Concavity over the convex set $\mathcal Q$ therefore establishes \eqref{eq:three-cut-support}.
Any achievable rate $R>R_*$ would yield $\bQ\in\mathcal Q$ with $F_0(\bQ)\ge R$, $F_1(\bQ)\ge R$, and $G(R_*,\bQ)\ge G(R,\bQ)\ge R$ by \lemref{lem:projected-converse}, contradicting \eqref{eq:three-cut-support} because $m_0-\beta>0$ and $m_1\ge0$.

In part~2), helper~$1$ sends an independent unit-variance Gaussian codeword of rate $c_1$, which the receiver decodes first.
This codeword needs no helper-$1$ phase knowledge at the transmitter, since known block phases preserve circular Gaussian mutual information at the receiver.
Pairing this codeword with the single-helper Gaussian optimizer for the local array and helper~$2$ achieves $c_1+\Ctwo$ by Sylvester's determinant identity and \eqref{eq:independent-helper-test}.
Conversely, for any achievable rate $R$, \lemref{lem:projected-converse} supplies $\bQ\in\mathcal Q$ satisfying $R\le\min\{F_1(\bQ),F_{12}(\bQ)\}$.
Linearly regressing $(\xb,A_2)$ on $A_1$ under $\bQ$ produces a Hermitian positive semidefinite residual covariance for the local array and helper~$2$ obeying trace cap $\Pb$ and variance cap $1$ whose single-helper wireless and helper-$2$ cuts equal $F_1(\bQ)-c_1$ and $F_{12}(\bQ)-c_1$.
Hence $R-c_1\le\min\{F_1(\bQ)-c_1,F_{12}(\bQ)-c_1\}\le\Ctwo$ by \lemref{lem:one-helper-capacity}.
\end{proof}

\begin{figure*}[!t]
 \centering
 \includegraphics[width=\textwidth]{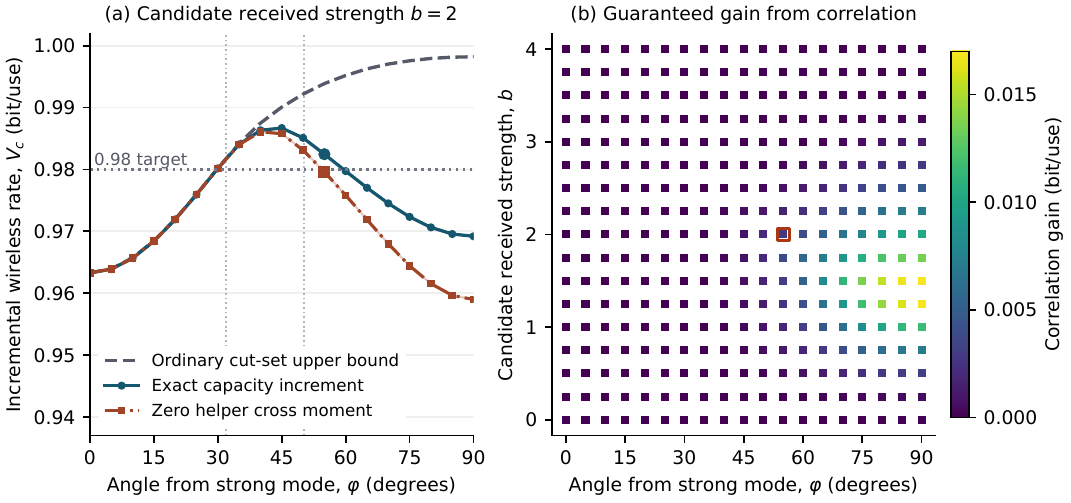}
 \caption{Incremental wireless rate $\Marginal$ versus candidate angle $\varphi$ from the strong local mode in (a) and guaranteed rate gain from helper correlation across $323$ angle-and-strength pairs in (b), for local channel $\diag(\sqrt{3/2},1)$, local power $\Pb=7/3$, incumbent strength $5/2$ on the weak mode, unit helper powers, separate one-bit wires, equiprobable binary phases, and $\Tcoh=1$ with baseline $\Cold=\log_2 12$.
 (a)~At $b=2$, the exact capacity increment (solid circles) is established across $\varphi\in[0^\circ,90^\circ]$ by gluing \propref{prop:active-cut-extensions} and \thmref{thm:finite-capacity} across $\varphi_1\approx31.914^\circ$ and $\varphi_2\approx50.130^\circ$ (vertical dotted lines).
 It meets the ordinary cut-set upper bound (dashed) and the zero-cross-moment curve (dash-dot squares) on $[0^\circ,\varphi_1]$, where all three curves agree within the plotted line width, and lies strictly under the cut-set bound for $\varphi>\varphi_1$, with $0.969196$ versus $0.99821$ bit/use at $90^\circ$.
 Outward-rounded interval enclosures have width smaller than $7.3\times10^{-9}$ bit/use on capacity and smaller than $5.0\times10^{-5}$ bit/use on the zero-cross-moment reference.
 (b)~Lower bound on the correlation gain, which peaks at $0.01685$ bit/use at $(\varphi,b)=(90^\circ,1.5)$.
 At $(\varphi,b)=(55^\circ,2)$, marked by the enlarged symbols in (a) and the outlined square in (b), correlated coding exceeds the $0.98$-bit/use target at $0.98246$ bit/use, whereas every zero-cross-moment code stays under it at $0.97963$ bit/use.}
 \label{fig:correlation}
\end{figure*}

\begin{table}[!t]
 \centering
 \caption{Channel matrices, power and wire budgets, qualifying root, exact capacity, and rational cut-set witness for the noncollinear example satisfying \thmref{thm:finite-capacity}.}
 \label{tab:exact-certificate}
 \begin{tabular}{@{}ll@{}}
 \hline
 Quantity & Value \\
 \hline
 $\bW=\bW'$ & $\diag(1,2/3)$ \\
 $\bu_{1,2}$ & $(\sqrt{31/80},\ \pm\sqrt{31/160})\Trans$ \\
 $\Pb,\ P_1,\ P_2$ & $121/120,\ 1,\ 1$ \\
 $c_1=c_2$ & $\log_2[31/(8\sqrt5)]$ \\
 Qualifying root $(\rho,m,\nu)$ & $(1/31,1/2,1)$ \\
 $\bD,\ \bT$ & $\diag(4/5,3/8),\ \diag(1/4,1/3)$ \\
 $\bK,\ \bV$ & $\diag(5/4,4/3),\ \diag(5/2,2)$ \\
 $\det\bV/\det\bK$ & $3$ \\
 $2^{c_i}\det[\cdot]/\det\bK$ in \eqref{eq:certificate-singletons}, $i=1,2$ & $27/(4\sqrt5)\approx3.01869>3$ \\
 Exact capacity $R_*$ & $\log_2(15/2)\approx2.90689$ bit/use \\
 Rational cut-set witness & $2.91059$ bit/use ($>R_*$) \\
 \hline
 \end{tabular}
\end{table}

\subsection{Exact example and proof boundary}

An exact noncollinear example satisfies every hypothesis with two powered private modes.
\tabref{tab:exact-certificate} lists its parameters and qualifying root under $\Hb=\bW^{-1/2}$ and $\bh_i=\bW^{-1/2}\bu_i$, whose physical helper columns have normalized inner product $1/7$ and are neither collinear nor orthogonal.
Its private covariance has positive diagonal entries $1/4$ and $2/3$.
Both individual-wire inequalities in \eqref{eq:certificate-singletons} hold strictly, as each singleton determinant scaled by $2^{c_i}$ equals $9\sqrt5/4\approx5.031$ while $\det\bV=5$, establishing exact capacity $\log_2(15/2)\approx2.906891$ bit/use.

\begin{remark}[Rational cut-set witness on the noncollinear channel]\label{rem:table1-cutset}
To verify a strict cut-set gap on the noncollinear channel of \tabref{tab:exact-certificate}, choose a rational feasible covariance $\bQ_{\mathsf{cs}}$ with helper correlation $\rho_{\mathsf{cs}}=5/62$, coherent local loading $\bT_{\mathsf{cs}}$, and private local covariance $\bP_{\mathsf{cs}}$ satisfying exact local trace power $\Pb=121/120$:
\begin{align}
 \bT_{\mathsf{cs}}&=\diag\!\left(\frac14,\frac{8}{25}\right),
 &\bP_{\mathsf{cs}}&=\diag\!\left(\frac{6}{25},\frac{1{,}630{,}823}{2{,}400{,}000}\right).
 \label{eq:table1-cutset-witness}
\end{align}
Let $\widetilde{\bK}_{\mathcal J}$ denote the prediction error covariance $\bK_{\mathcal J}$ of \defref{def:gaussian-rates} in the cost-weighted coordinates of \defref{def:cost-weighted}, so that $\det\bK_{\mathcal J}=\det\widetilde{\bK}_{\mathcal J}/\det\bW'$ with $\det\bW'=2/3$.
Exact rational arithmetic at $\bQ_{\mathsf{cs}}$ gives
\begin{align}
 \det\widetilde{\bK}_0&=\frac{1{,}026{,}630{,}651}{204{,}800{,}000}>5,
 &(\det\widetilde{\bK}_1)^2&>\frac{8000}{961},\label{eq:table1-cutset-v01}\\
 \det\widetilde{\bK}_{12}&=\frac{33{,}385{,}171}{20{,}000{,}000}>\frac{1600}{961},
 \label{eq:table1-cutset-determinants}
\end{align}
proving $\min_{\mathcal J}F_{\mathcal J}(\bQ_{\mathsf{cs}})\approx2.910592>\log_2(15/2)$, while numerical optimization of the four-term cut-set bound reaches $2.910907$ bit/use, exceeding operational capacity by $0.00402$ bit/use.
\end{remark}

At finite strength, the projected converse proves that the Gaussian inner bound is the capacity at operating points where the ordinary cut-set bound is strictly larger.
Together, \thmref{thm:finite-capacity} and \propref{prop:active-cut-extensions} establish exact capacity across $\varphi\in[0^\circ,90^\circ]$, measured from the strong local mode, in \figref{fig:correlation}(a) at $b=2$.
The three smooth branches meet at $\varphi_1\approx31.914003^\circ$ and $\varphi_2\approx50.129769^\circ$ in \tabref{tab:finite-strength-angles}.
On $[0^\circ,\varphi_1]$, the independent-incumbent capacity in \propref{prop:active-cut-extensions} part~2 matches the cut-set bound.
On $[\varphi_1,\varphi_2]$, the three-cut active-singleton branch follows from \propref{prop:active-cut-extensions} part~1.
This branch contains the global peak $0.986791$ bit/use near $43.400^\circ$.
On $[\varphi_2,90^\circ]$, \thmref{thm:finite-capacity} gives the two-cut interior branch.
At $90^\circ$, the capacity increment is $0.969196$ bit/use, compared with ordinary cut-set increments of $0.99598$ for the witness and $0.99821$ bit/use at the optimum.

Allowing helper correlation can change whether the candidate's incremental rate reaches a prescribed target at fixed powers and wire rates.
The zero-cross-moment comparison constrains the effective helper cross moment to vanish only after pooling across messages, states, seeds, and uses, still permitting dependent helper waveforms whose cross moments cancel across uses or states while allowing the local station to correlate freely with each helper.
At $\varphi=55^\circ$ and $b=2$ in \figref{fig:correlation}(a), correlated separate-bin coding achieves an increment greater than $0.98246$ bit/use whereas every zero-cross-moment code achieves an increment less than $0.97963$ bit/use by \remref{rem:zero-cross-moment-certificate}, reversing whether the candidate meets a $0.98$-bit/use target.
We evaluated $323$ angle-and-strength pairs in \figref{fig:correlation}(b).
Across all pairs, outward-rounded capacity enclosures have width at most $8.5\times10^{-9}$ bit/use.
The zero-cross-moment enclosures have width at most $6.2\times10^{-5}$ bit/use.
The guaranteed correlation gain peaks at $0.01685$ bit/use at $90^\circ$ and $b=1.5$.
The gain stays less than $3\times10^{-4}$ bit/use for all $\varphi\le40^\circ$.

\begin{remark}[Zero-cross-moment dual certificate]\label{rem:zero-cross-moment-certificate}
By \lemref{lem:projected-converse}, the rate $R$ of every zero-cross-moment code satisfies
\begin{align}
 R&\le\max_{\bQ\in\mathcal Q_0}\min_{\mathcal J\subseteq\{1,2\}}F_{\mathcal J}(\bQ),
 \label{eq:zero-cross-moment-bound}
\end{align}
where $\mathcal Q_0=\{\bQ\in\mathcal Q:Q_{\Nt+1,\Nt+2}=0\}$.
At $\bQ_{\mathsf{ref}}\in\mathcal Q$ where the cuts are differentiable, let $\bG_{\mathcal J}=\nabla_{\bQ}F_{\mathcal J}(\bQ_{\mathsf{ref}})$.
For nonnegative weights $w_{\mathcal J}$ summing to one, nonnegative power multipliers $\lambda_{\mathrm b},\lambda_1,\lambda_2$, and $\mu\in\mathbb C$ satisfying
\begin{align}
 &\diag(\lambda_{\mathrm b}\Id_{\Nt},\lambda_1,\lambda_2)
 +\begin{bmatrix}\mathbf 0&\mathbf 0\\\mathbf 0&\begin{smallmatrix}0&\mu\\\mu^*&0\end{smallmatrix}\end{bmatrix}
 \succeq\sum_{\mathcal J\subseteq\{1,2\}}w_{\mathcal J}\bG_{\mathcal J},
 \label{eq:zero-cross-moment-dual}
\end{align}
concavity of $F_{\mathcal J}$ on $\mathcal Q$ yields the global upper bound
\begin{align}
 \max_{\bQ\in\mathcal Q_0}\min_{\mathcal J\subseteq\{1,2\}}F_{\mathcal J}(\bQ)
 &\le\sum_{\mathcal J\subseteq\{1,2\}}w_{\mathcal J}
    \bigl[F_{\mathcal J}(\bQ_{\mathsf{ref}})-\tr(\bG_{\mathcal J}\bQ_{\mathsf{ref}})\bigr]\notag\\
 &\quad+\lambda_{\mathrm b}\Pb+\lambda_1+\lambda_2,
 \label{eq:zero-cross-moment-support}
\end{align}
while independent Gaussian helper codebooks provide the matching inner bound.
At $(\varphi,b)=(55^\circ,2)$ in \figref{fig:correlation}(a), choose the real symmetric $\bQ_{\mathsf{ref}}$ with helper block $\Id_2$ and first two rows
$10^{-7}\left[\begin{smallmatrix}14224035 & -401553 & -368573 & 849836\\ -401553 & 9109298 & 1038408 & 606356\end{smallmatrix}\right]$.
Set $w_0=0.1704914$, $w_{12}=1-w_0$, $w_1=w_2=0$, and $(\lambda_{\mathrm b},\lambda_1,\lambda_2,\mu)=10^{-7}(6724784,1104113,850936,644784)$.
With outward rounding, the slack in \eqref{eq:zero-cross-moment-dual} has positive leading principal minors and \eqref{eq:zero-cross-moment-support} gives $R-\Cold<0.97963$ bit/use.
\end{remark}
\section{Weak-helper incremental rate and finite-wire guarantees}\label{sec:weak-helper}

A weak candidate gains rate of amplitude order when its direction is powered and retains a guaranteed fraction of the ideal amplitude coefficient at any positive wire rate, whereas delivering every new wired bit requires received strength bounded away from zero.
In this section, we establish the guaranteed fraction of the ideal amplitude coefficient achieved by any positive candidate wire, characterize which spatial directions yield amplitude-order gain under partial incumbent wire use, and determine the finite received-strength threshold at which a candidate delivers its entire wire rate.

\subsection{Powered directions and a finite new wire}

Any positive candidate wire guarantees at least the fraction $\sqrt{1-2^{-c}}$ of a positive ideal amplitude coefficient without upgrading the incumbent wires.
\begin{definition}[Multi-incumbent setting and candidate-wire power fraction]\label{def:wire-fraction}
To state our finite-wire retention and saturation results for any finite installed set $\mathcal I$ of single-antenna incumbents, let each incumbent have its own fixed spatial column, independent block-constant phases, separate positive wire rate, and separate positive average power limit.
Replacing the single incumbent term in \eqref{eq:physical-channel} by the sum over $\mathcal I$ under separate station index maps, helper encoders, and average node power constraints as in \defref{def:physical-channel}, define the old-installation capacity $\Cold$, two-stage finite-wire capacity $\Cc(b)$, ideal-candidate capacity $\Cinf(b)$, and incremental rates $\Marginal(b)$ and $\IdealMarginal(b)$ as in \defref{def:incremental-rates} with every incumbent in $\mathcal I$ installed and only the candidate upgraded in the ideal benchmark.
When the limit exists, define the ideal amplitude coefficient and the candidate-wire useful power fraction for wire rate $c>0$ by
\begin{align}
 D_\infty&=\lim_{b\downarrow 0}\frac{\IdealMarginal(b)}{\sqrt b},
 &\WireFrac&=1-2^{-c}.
 \label{eq:wire-useful-fraction}
\end{align}
\end{definition}

\begin{proposition}[Finite-wire marginal guarantee]\label{prop:wire-fraction}
Under \defref{def:wire-fraction} with independent state blocks and separate per-node average power constraints, every received strength $b\ge 0$ satisfies
\begin{align}
 \IdealMarginal(\WireFrac b)-\log_2\!\bigl(1+(1-\WireFrac)b\bigr)
 \le\Marginal(b)\le\IdealMarginal(b).
 \label{eq:finite-wire-sandwich}
\end{align}
Whenever the ideal incremental rate has a positive finite ideal amplitude coefficient $D_\infty$ as $b\downarrow 0$, the achieved amplitude fraction satisfies
\begin{align}
 \sqrt{1-2^{-c}}\le
 \liminf_{b\downarrow0}\frac{\Marginal(b)}{\IdealMarginal(b)}
 \le\limsup_{b\downarrow0}\frac{\Marginal(b)}{\IdealMarginal(b)}\le1,
 \label{eq:sharp-wire-fraction}
\end{align}
and $\sqrt{1-2^{-c}}$ is the largest lower constant that holds for every installation, approached as local received power grows without bound.
\end{proposition}
\begin{proof}
Revealing the message and state sequence to the candidate enlarges the admissible encoder set and gives the upper inequality in~\eqref{eq:finite-wire-sandwich}.
For the lower bound, choose any positive $\kappa<\WireFrac$, rate slack $\eta_0>0$, and blocklength-$n$ deterministic ideal-candidate code over complete coherence blocks at reduced strength $\kappa b$ whose uniform inner message $V$ achieves normalized mutual information at least $\Cinf(\kappa b)-\eta_0$ with the ideal output given the state sequence $\Phi^n$, and whose unrotated candidate transmit block $\CandWave$ has expected energy at most $n$.
Clip and round $\CandWave$ onto a finite complex grid without increasing its Euclidean norm to form $\CandQuant$ within mean squared error $\delta>0$.
Using independent standard proper Gaussian dither $\GaussN\sim\mathcal{CN}(\mathbf 0,\Id_n)$, form the Gaussian test-channel block $\widehat{\CandWave}$ and round it onto a second finite grid without increasing its norm to obtain $\widetilde{\CandWave}$ within mean squared error $\delta$:
\begin{align}
 \widehat{\CandWave}&=\sqrt\kappa\,\CandQuant+\sqrt{1-\kappa}\,\GaussN,
 \label{eq:candidate-reconstruction}\\
 \EE\|\widetilde{\CandWave}\|^2&\le n,\qquad
 I(\CandQuant\msep\widetilde{\CandWave})
 \le I(\CandQuant\msep\widehat{\CandWave})
 \le n\log_2\frac1{1-\kappa}<nc,
 \label{eq:candidate-covering-cost}
\end{align}
where the first mutual-information bound follows from data processing.

Construct an outer code across $K$ supersymbols of $n$ channel uses each by drawing $\lceil 2^{KnR}\rceil$ outer codewords $V^K(w_{\mathsf{out}})$ independently and uniformly over the inner message alphabet and drawing a candidate covering codebook of $\lfloor 2^{KnR_{\mathsf{cov}}}\rfloor$ sequences independently from the marginal distribution of $\widetilde{\CandWave}$ at covering rate $R_{\mathsf{cov}}$ strictly between $\frac1n I(\CandQuant\msep\widetilde{\CandWave})$ and $c$.
Given the outer message and the $K$ independent state supersymbols, in each supersymbol the local station applies the fixed length-$n$ incumbent index maps and local waveform map to the corresponding inner symbol and state block and computes the quantized target symbol.
Across the $K$ supersymbols, the local station picks a covering sequence $\widetilde{\CandWave}^K$ jointly typical with $\CandQuant^K$, sending a reserved zero sequence if none exists or if empirical candidate energy exceeds its per-block budget by $\delta$, and forwards its index over the candidate wire.
Fix any finite measurable partition of the single-supersymbol receiver observation $(\yv^n,\Phi^n)$ producing discrete output symbol $\widehat Y$.
Because the inner message, state block, and receiver noise are independent across supersymbols and $\widetilde{\CandWave}^K$ depends on $\CandQuant^K$ alone, conditioning on $(V^K,\CandQuant^K,\widetilde{\CandWave}^K)$ factors the continuous state and noise blocks across supersymbols with the same single-block conditional law as under the Gaussian test channel, making $\widehat Y^K$ the output of the memoryless discrete channel induced by that test channel.
By the covering lemma, the Markov lemma on the finite-alphabet triple $(V,\CandQuant,\widetilde{\CandWave})$, and the conditional typicality lemma~\cite[Lemmas~2.5, 3.3, and~12.1]{ElGamalKimNetworkInformationTheory2011}, the transmitted outer codeword and $\widehat Y^K$ are jointly typical with probability tending to one as $K$ grows.
A joint-typicality outer decoder therefore achieves every rate below $\frac1n I(V\msep\widehat Y)$ evaluated under the single-supersymbol test channel~\cite[Section~3.1.2]{ElGamalKimNetworkInformationTheory2011}, and refining the finite output partition approaches $\frac1n I(V\msep\yv_{\mathsf{test}}^n\mid\Phi^n)$~\cite[Section~8.5]{CoverThomasElementsInformationTheory2006}.

Under the single-supersymbol Gaussian test channel at physical strength $b$, circular symmetry preserves the standard Gaussian distribution of the phase-rotated dither.
Transmitting $\widetilde{\CandWave}$ produces the ideal-code output at strength $\kappa b$, independent rank-one Gaussian compression noise of per-use covariance $(1-\kappa)b\CandDir\CandDir^*$, and grid perturbations of mean squared error $O(b\delta)$.
The grid perturbations' output relative entropy across unit-variance Gaussian receiver noise vanishes as $\delta\downarrow 0$, so per-block mutual information converges~\cite[Corollary~4]{PolyanskiyWuWassersteinContinuityEntropyOuterBounds2016}.
Adding the rank-one Gaussian compression noise to identity receiver noise reduces per-use mutual information by at most $\log_2(1+(1-\kappa)b)$.
Letting the grid error and inner rate slack vanish and sending $\kappa\uparrow\WireFrac$ proves~\eqref{eq:finite-wire-sandwich}, and dividing by $\sqrt b$ yields~\eqref{eq:sharp-wire-fraction}.

For optimality of the constant, consider a scalar channel without incumbents having local received power $p>0$ and a static candidate of strength $b$.
Maximizing the two-cut minimum in~\eqref{eq:old-one-helper-capacity} restricts the limiting helper correlation as $b\downarrow 0$ to
\begin{align}
 \rho_*(p)&=\min\!\left\{1,\,\sqrt{(1+p^{-1})(1-2^{-c})}\right\},
 \label{eq:scalar-sharp-wire-fraction}
\end{align}
which equals the limiting ratio $\Marginal/\IdealMarginal$ at fixed $p$ and decreases to $\sqrt{1-2^{-c}}$ as $p\to\infty$.
\end{proof}

Under partial incumbent wire use, a weak candidate achieves amplitude-order gain precisely when its direction has positive received signal variance at the incumbent-only optimum.
\begin{proposition}[Powered-direction criterion]\label{prop:powered-direction}
Assume one incumbent under \defref{def:old-covariance} with $c_1>0$, $\Pb>0$, and $\OldCap<\Cl+c_1$.
Every optimizer of~\eqref{eq:old-one-helper-capacity} shares the same unique total received signal covariance $\OldSig$.
Fix any positive candidate wire rate $c$ and unit spatial direction $\CandDir$.
\begin{align}
 \CandDir^*\OldSig\CandDir>0
 &\quad\Longleftrightarrow\quad
 \liminf_{b\downarrow0}\frac{\Marginal(b)}{\sqrt b}>0,
 \label{eq:powered-direction-positive}\\
 \CandDir^*\OldSig\CandDir=0
 &\quad\Longleftrightarrow\quad
 \Marginal(b)=o(\sqrt b).
 \label{eq:powered-direction-zero}
\end{align}
When the left-hand side of~\eqref{eq:powered-direction-positive} holds, the incremental rate scales on the order of $\sqrt b$ as candidate strength vanishes.
\end{proposition}
\begin{proof}
In the ideal-wire benchmark, the candidate joins the local station to form an enlarged central transmitter with one finite-wire incumbent, so \lemref{lem:one-helper-capacity} and~\eqref{eq:old-one-helper-capacity} apply at every candidate strength $b=\epsilon^2\ge 0$.
Weight the enlarged wireless cut by $\lambda\in[0,1]$ and the enlarged wire cut by $1-\lambda$ to form the concave--linear saddle functional $\Upsilon_\epsilon(\widetilde{\OldJoint},\lambda)$, for which Sion's minimax theorem equates the maximin and minimax values.
At zero candidate strength, let $\mathcal O$ denote the compact convex set of primal optimizers of~\eqref{eq:old-one-helper-capacity} and $\Lambda\subseteq[0,1]$ the compact convex set of optimal dual weights.
Because maximizing the wire cut alone attains $\Cl+c_1>\OldCap$, zero cannot belong to $\Lambda$, so $\Lambda$ has a positive minimum $\lambda_{\min}>0$.
Strict concavity of the wireless log-determinant weighted by $\lambda\ge\lambda_{\min}$ forces every optimizer in $\mathcal O$ to share the same received signal covariance $\OldSig$.

Define $\Ky=\Id+\OldSig$ and $\Kp=\Id+\OldPriv$, both strictly positive definite, so their convex inverse combination satisfies across all $\lambda\in[0,1]$
\begin{align}
 \Llam&=\lambda\Ky^{-1}+(1-\lambda)\Kp^{-1}\succ\mathbf 0.
 \label{eq:direction-gradient}
\end{align}
Because both $\Ky$ and $\Kp$ dominate the identity matrix, the log-determinant has a Taylor expansion that holds uniformly across the compact feasible set:
\begin{align}
 \log_2\det(\bM+\epsilon\mathbf\Delta)&=\log_2\det\bM+\frac{\epsilon}{\ln 2}\tr(\bM^{-1}\mathbf\Delta)+O(\epsilon^2).
 \label{eq:logdet-expansion}
\end{align}
Maximizing the linear trace term over unit-variance candidate correlation with the incumbent common signal and local private innovation through Cauchy--Schwarz yields the directional slope
\begin{align}
 \Psi(\OldJoint,\lambda)&=\frac{2}{\ln 2}\Bigl(\lambda^2|\OldCommon^*\Ky^{-1}\CandDir|^2
 +\CandDir^*\Llam\OldPriv\Llam\CandDir\Bigr)^{1/2}.
 \label{eq:ideal-direction-derivative}
\end{align}
Evaluating perturbed primal--dual saddle points of $\Upsilon_\epsilon$ against $\mathcal O$ and $\Lambda$ yields the sandwich
\begin{align}
 \max_{\OldJoint\in\mathcal O}\min_{\lambda\in\Lambda}\Psi(\OldJoint,\lambda)
 &\le\liminf_{\epsilon\downarrow 0}\frac{\IdealMarginal(\epsilon^2)}{\epsilon}\notag\\
 &\le\limsup_{\epsilon\downarrow 0}\frac{\IdealMarginal(\epsilon^2)}{\epsilon}
 \le\min_{\lambda\in\Lambda}\max_{\OldJoint\in\mathcal O}\Psi(\OldJoint,\lambda).
 \label{eq:saddle-sandwich}
\end{align}
Because $\Psi(\OldJoint,\lambda)$ equals the maximized linear perturbation of a concave--linear functional over a compact convex set, Sion's minimax theorem equates the outer extremes of~\eqref{eq:saddle-sandwich} to a single ideal amplitude coefficient $D_\infty$ in~\eqref{eq:wire-useful-fraction}, even when the two cuts tie.
If $\CandDir^*\OldSig\CandDir=0$, both $\OldCommon^*\CandDir$ and $\OldPriv\CandDir$ vanish, and the rank-one relation between $\Ky^{-1}\OldCommon$ and $\Kp^{-1}\OldCommon$ forces both terms in~\eqref{eq:ideal-direction-derivative} to vanish, giving $D_\infty=0$.
Conversely, if $D_\infty=0$, compactness yields an optimal weight in $\Lambda$ where $\OldCommon^*\Ky^{-1}\CandDir=0$ and $\OldPriv^{1/2}\Llam\CandDir=\mathbf 0$, which forces $\Kp^{-1}\CandDir$ and $\Ky^{-1}\CandDir$ to equal $\CandDir$ and implies $\CandDir^*\OldSig\CandDir=0$.
Combining this equivalence with \propref{prop:wire-fraction} proves~\eqref{eq:powered-direction-positive}--\eqref{eq:powered-direction-zero}.
\end{proof}

\begin{remark}[Comparison with conferencing encoders]\label{rem:conferencing-slope}
Whereas conferencing encoders exhibit unbounded rate gain per cooperation bit as the conferencing rate vanishes at fixed channel strength~\cite[Proposition~7 and Corollary~9]{NoorzadEtAlUnboundedBenefitEncoderCooperation2018}, the powered-direction criterion in \propref{prop:powered-direction} holds wire rates fixed and tracks the coherent-combining amplitude slope as candidate wireless strength vanishes.
\end{remark}

\subsection{Delivering every new wired bit}

For saturated incumbents, the candidate delivers its whole wire rate exactly when every helper-subset decoding inequality is satisfied.
\begin{definition}[Subset rate margins]\label{def:subset-margins}
Under the multi-incumbent setting of \defref{def:wire-fraction} with installed helper set $\mathcal I$, let $\bQ_{\mathrm{b},0}$ denote the local-only water-filling transmit covariance achieving $\Cl$, which is the unique maximizer whose range is orthogonal to the null space of $\Hb$.
For each subset $\mathcal D\subseteq\mathcal I$ with wire-rate sum $c(\mathcal D)$, define the local signal-plus-noise covariance $\NoisyOld$, the independent-helper subset covariance $\SubsetSignal$, the subset rate margin $\SubsetSlack$, and the candidate directional gain $\SubsetGain$ by
\begin{align}
 \NoisyOld&=\Id+\Hb\bQ_{\mathrm{b},0}\Hb^*,\qquad
 \SubsetSignal=\sum_{i\in\mathcal D}\bg_i\bg_i^*,
 \label{eq:saturation-covariances}\\
 \SubsetSlack&=\log_2\frac{\det(\NoisyOld+\SubsetSignal)}{\det\NoisyOld}-c(\mathcal D),
 \label{eq:saturation-slack-gain}\\
 \SubsetGain&=\CandDir^*(\NoisyOld+\SubsetSignal)^{-1}\CandDir.
 \label{eq:saturation-candidate-gain}
\end{align}
\end{definition}

\begin{proposition}[Full-wire strength threshold]\label{prop:full-wire}
Suppose the installed helpers in $\mathcal I$ saturate their wires together with the local station, achieving $\Cold=\Cl+\sum_{i\in\mathcal I}c_i$.
Then adding the candidate yields $\Marginal(b)=c$ if and only if
\begin{align}
 b\ge\FullStrength
 =\max_{\mathcal D\subseteq\mathcal I}\frac{[2^{c-\SubsetSlack}-1]_+}{\SubsetGain},
 \label{eq:full-wire-strength}
\end{align}
with the empty subset included at zero margin $s_\varnothing=0$.
\end{proposition}
\begin{proof}
For achievability when $b\ge\FullStrength$, assign independent submessages of rates $c_i$ for each installed helper, rate $c$ for the candidate, and rate $\Cl$ for the local array to independent Gaussian codebooks.
Known block phases at the receiver leave the independent Gaussian multiple-access capacity region invariant.
Incumbent wire saturation already implies nonnegative subset margins across all subsets of $\mathcal I$ by \lemref{lem:appendix-wringing}.
For every subset $\mathcal D$ joined by the candidate, Sylvester's determinant identity adds $\log_2(1+b\SubsetGain)$ to the wireless margin and meets $c(\mathcal D)+c$ by~\eqref{eq:full-wire-strength}.
Jointly decoding all helpers first while treating the local signal as Gaussian noise $\NoisyOld$, then subtracting the helpers and decoding the local message, achieves $\Cold+c$.

For the converse when $\Cc(b)=\Cold+c$, revealing all helper indices in Fano's inequality forces each normalized index entropy toward its wire rate, pairwise index mutual information toward zero, and conditional local output entropy toward $\Cl$.
Strict concavity pins the conditional local received covariance to $\Hb\bQ_{\mathrm{b},0}\Hb^*$ with vanishing linear-prediction cross covariance between the local array and helpers.
Under finite alphabets or per-codeword peak power bounds, vanishing index mutual information forces near-product helper laws through the wringing lemma of~\cite{DueckStrongConverseCodingTheoremMultipleAccess1981,AhlswedeElementaryProofStrongConverseTheorem1982}, in the mutual-information form of~\cite[Theorem~1 and Lemma~1]{SaeediBidokhtiKramerApplicationWringingLemmaMultipleAccess2014} and as applied in~\cite[Corollary~V.1 and Lemma~VI.5]{NoorzadEtAlNegligibleCooperationContrastingMaximalAverage2021}, and through strong-converse quantization~\cite[Definition~6 and Lemma~3]{FongTanProofStrongConverseTheoremGaussian2016}.
Under per-node average power constraints~\eqref{eq:node-powers}, \lemref{lem:appendix-wringing} in \appref{app:wringing} establishes the multi-antenna subset bound for every subset containing the candidate, yielding $c\le\SubsetSlack+\log_2(1+b\SubsetGain)$, which rearranges to~\eqref{eq:full-wire-strength}.
\end{proof}

Full wire delivery thus requires received strength bounded away from zero, whereas weak-helper reinforcement operates near zero strength at an angle- and phase-dependent wire cost examined next.
\section{The wire cost of full reinforcement near alignment}\label{sec:alignment}

Near spatial alignment, the candidate wire rate required to attain the entire ideal amplitude coefficient depends on the relative-phase alphabet.
We analyze a two-stream regime where both local singular modes receive positive power and the incumbent wire rate exceeds the incumbent-mode rate $\StreamRate$ of \defref{def:two-powered-streams}, taking blocklength to infinity first, candidate strength to zero second, and angular separation to zero third at fixed coherence length.

\subsection{Finite relative-phase alphabets}

The wire threshold for the entire ideal amplitude coefficient can jump between exact alignment and arbitrarily small positive tilt.
At exact alignment, the candidate couples only to the incumbent's stream, whereas at any positive tilt attaining the ideal amplitude coefficient requires coherent correlation with both powered streams and charges the transverse stream and index overlap across the two separate wires.
\begin{definition}[Two powered old streams]\label{def:two-powered-streams}
Consider two local singular modes with positive singular values $\sigma_1$ and $\sigma_2$ under local trace power $\Pb$, an incumbent of unit transmit power and received amplitude $a>0$ on the second mode, and independent coherence blocks of length $\Tcoh$ whose per-block relative phase $\Delta_\phi$ equals $\phi_2[j]-\phi_1[j]$ modulo $2\pi$ at every use $j$ of the block.
Assume the incumbent-installed optimization allocates strictly positive local power $\LocalSplit$ strictly between zero and $\Pb$ to the second mode, giving mode amplitudes $a_1$ and $a_2$, incumbent-mode rate $\StreamRate$, and two-stream old rate $\OldRate$:
\begin{align}
 \LocalSplit&=\underset{0\le x\le\Pb}{\operatorname{arg\,max}}
 \log_2\!\Bigl[\bigl(1+\sigma_1^2(\Pb-x)\bigr)\nonumber\\
 &\quad{}\cdot\bigl(1+(a+\sigma_2\sqrt x)^2\bigr)\Bigr],
 \label{eq:alignment-local-split}\\
 a_1&=\sigma_1\sqrt{\Pb-\LocalSplit},\qquad a_2=a+\sigma_2\sqrt{\LocalSplit},
 \label{eq:alignment-amplitudes}\\
 \StreamRate&=\log_2(1+a_2^2),\qquad
 \OldRate=\log_2(1+a_1^2)+\StreamRate.
 \label{eq:alignment-old-rates}
\end{align}
Assume the fixed incumbent wire satisfies $c_1>\StreamRate$, which is the condition under which the incumbent-only capacity $\OldCap$ equals $\OldRate$.
Let $\theta$ in $[0,\pi/2]$ measure the candidate spatial angle from the incumbent mode with direction vector $\CandDir=(\sin\theta,\cos\theta)\Trans$, and define the mode sensitivities $\mu_1$ and $\mu_2$, directional norm $d_\theta$, normalized weights $\alpha$ and $\beta$, and ideal amplitude coefficient $\WeakCoeff(\theta)$ by
\begin{align}
 \mu_1&=\frac{a_1}{1+a_1^2},\qquad \mu_2=\frac{a_2}{1+a_2^2},
 \label{eq:alignment-sensitivity}\\
 d_\theta&=\sqrt{\mu_1^2\sin^2\theta+\mu_2^2\cos^2\theta},
 \label{eq:alignment-weight-norm}\\
 \alpha&=\frac{\mu_1\sin\theta}{d_\theta},\qquad
 \beta=\frac{\mu_2\cos\theta}{d_\theta},\qquad
 \WeakCoeff(\theta)=\frac{2d_\theta}{\ln2}.
 \label{eq:alignment-ideal-coefficient}
\end{align}
Because $c_1>\StreamRate$ makes the incumbent wire cut slack in \eqref{eq:old-one-helper-capacity}, evaluating \eqref{eq:ideal-direction-derivative} at $\lambda=1$ confirms that $\WeakCoeff(\theta)$ equals the ideal amplitude coefficient $D_\infty$ of \defref{def:wire-fraction} and \propref{prop:powered-direction}.
Let $\ReqWire(\theta)$ denote the infimum candidate wire rate $c_2$ for which $\Marginal(b)/\sqrt b$ converges to $\WeakCoeff(\theta)$ as $b\downarrow 0$ at fixed powers, fixed incumbent wire, fixed coherence length, and fixed direction.
\end{definition}

\begin{proposition}[Finite-phase alignment thresholds]\label{prop:finite-phase-alignment}
Assume the two-powered-mode conditions of \defref{def:two-powered-streams} with $c_1>\StreamRate$, and let the phase factor $e^{\ii\Delta_\phi}$ be IID across coherence blocks and uniform on the $q$th roots of unity, where unit alphabet size denotes constant known phase.
Let $\Xi$ be uniform on the $q$th roots of unity, independent of standard proper Gaussian $\Tcoh$-vectors $\RawInc$ and $\GaussN$, and define the phase-description rate $\PhaseOver$ and rotation-message rate $\PhaseRate$ by
\begin{align}
 \PhaseOver&=\frac{\log_2q}{\Tcoh},\qquad
 \PhaseRate=\frac1{\Tcoh}I(\Xi\msep a_2\Xi\RawInc+\GaussN\mid\RawInc).
 \label{eq:finite-phase-rates}
\end{align}
Then
\begin{align}
 \ReqWire(0)&=\max\{\StreamRate,\,2\StreamRate+\PhaseOver-\PhaseRate-c_1\},
 \label{eq:aligned-finite-wire}\\
 \lim_{\theta\downarrow0,\,\theta>0}\ReqWire(\theta)
 &=\max\{\StreamRate,\,\OldRate+\StreamRate+\PhaseOver-\PhaseRate-c_1\}.
 \label{eq:oblique-finite-wire-limit}
\end{align}
\end{proposition}

The sum of separate wire rates must account for the dependence between indices as well as the data and relative-phase information.
\begin{proof}[Converse for \propref{prop:finite-phase-alignment}]
For any block-IID relative-phase law, let $\Gamma_{\Tcoh}$ follow a Gamma distribution of shape $\Tcoh$ and unit scale independently of $\Delta_\phi$ and unit-variance proper Gaussian noise $N$, and define the angular signal-to-noise ratio (SNR) $\kappa$ and per-block noisy phase information $\PhaseInfo$ by
\begin{align}
 \kappa&=\frac{\beta^2}{\alpha^2},\qquad
 \PhaseInfo(\kappa)
 =I(\Delta_\phi\msep\sqrt{\kappa\Gamma_{\Tcoh}}e^{-\ii\Delta_\phi}+N\mid\Gamma_{\Tcoh}).
 \label{eq:noisy-phase-information}
\end{align}
Let $\GaussZ$ be an independent standard proper Gaussian $\Tcoh$-vector.
Attaining the ideal amplitude coefficient at a fixed oblique angle forces the limiting candidate raw block $\RawCand$ and wire rates to satisfy
\begin{align}
 \RawCand&=e^{-\ii\Delta_\phi}(\beta\RawInc+\alpha\GaussZ),
 \label{eq:ideal-raw-candidate}\\
 c_1+c_2&\ge\OldRate+\frac{\PhaseInfo(\kappa)}{\Tcoh}
       +\frac{I(a_2\RawInc+\GaussN\msep\RawCand)}{\Tcoh},
 \label{eq:separate-index-lower}\\
 \frac{I(a_2\RawInc+\GaussN\msep\RawCand)}{\Tcoh}
 &=\StreamRate-\log_2(1+a_2^2\alpha^2)\notag\\
 &\quad-\frac1{\Tcoh}\PhaseInfo\!\left(\frac{a_2^2\beta^2}{1+a_2^2\alpha^2}\right),
 \label{eq:overlap-information}\\
 c_2&\ge r_{\mathsf{cand}}=-\log_2\!\left(\frac{\alpha^2}{1+a_1^2}+\frac{\beta^2}{1+a_2^2}\right),
 \label{eq:candidate-singleton-rate}
\end{align}
where $r_{\mathsf{cand}}$ is the candidate singleton rate, the lower bound on $c_2$ obtained by revealing the candidate index.

Take any sequence of reliable codes whose rate $R_n$ approaches $\OldRate+\WeakCoeff(\theta)\sqrt b$ within $o(\sqrt b)$ and whose Fano error is $o(\sqrt b)$ as candidate strength vanishes.
In a uniformly drawn coherence block with empirical unrotated helper blocks $\widetilde{\RawInc},\widetilde{\RawCand}$ and normalized first-mode local block $\widetilde{\GaussZ}$, bounding per-block output differential entropy against the two-mode Gaussian maximum bounds the zero-order output relative-entropy deficit to order $\sqrt b$ and yields
\begin{align}
 \frac{R_n-\OldRate}{\sqrt b}
 &\le\frac{2d_\theta}{\ln 2}\,\frac1{\Tcoh}\operatorname{Re}\EE\bigl\langle\beta\widetilde{\RawInc}+\alpha\widetilde{\GaussZ},\,e^{\ii\Delta_\phi}\widetilde{\RawCand}\bigr\rangle+o(1),\label{eq:alignment-cs-deficit}\\
 \frac1{\Tcoh}\EE\bigl\|\widetilde{\RawCand}-e^{-\ii\Delta_\phi}(\beta\widetilde{\RawInc}+\alpha\widetilde{\GaussZ})\bigr\|^2
 &\le 2-\frac{2}{\Tcoh}\operatorname{Re}\EE\bigl\langle\beta\widetilde{\RawInc}+\alpha\widetilde{\GaussZ},\,e^{\ii\Delta_\phi}\widetilde{\RawCand}\bigr\rangle+o(1).
 \label{eq:alignment-mse-pin}
\end{align}
Pinsker's inequality and Gaussian deconvolution imply joint weak convergence of the de-rotated incumbent block, transverse local block, and relative phase to independent variables $\RawInc$, $\GaussZ$, and $\Delta_\phi$ with unit per-coordinate limits.
Comparing \eqref{eq:alignment-cs-deficit} against $\WeakCoeff(\theta)$ forces the inner product in \eqref{eq:alignment-mse-pin} to approach unity, driving the mean-square residual in \eqref{eq:alignment-mse-pin} to zero and establishing \eqref{eq:ideal-raw-candidate}.

Conditioned on all installed seeds $\Omega$, the chain rule expands the sum of individual index entropies as
\begin{align}
 n(c_1+c_2)&\ge H(J_1\mid\Omega)+H(J_2\mid\Omega)\notag\\
 &=H(J_1,J_2\mid\Omega)+I(J_1\msep J_2\mid\Omega).
 \label{eq:index-sum-chain-rule}
\end{align}
Because $\alpha$ stays positive and fixed as candidate strength vanishes, knowing both indices, the state sequence, and the seeds reconstructs both helper blocks and recovers the transverse local block up to vanishing mean-square error.
Across independent unit-variance Gaussian receiver noise, vanishing mean-square error drives conditional wireless message information to zero and bounds $H(J_1,J_2\mid\Delta_\phi^{m_{\mathsf{blk}}},\Omega)/n$ from below by $\OldRate$ through Fano's inequality.
Meanwhile, block independence, data processing to the empirical helper blocks, and lower semicontinuity of mutual information lower-bound $I(\Delta_\phi^{m_{\mathsf{blk}}}\msep J_1,J_2\mid\Omega)/n$ by $\PhaseInfo(\kappa)/\Tcoh$ in the limit.
To lower-bound the index mutual information in \eqref{eq:index-sum-chain-rule}, pass the incumbent block through an independent virtual Gaussian channel of amplitude $a_2$: mean-square convergence to \eqref{eq:ideal-raw-candidate} implies quadratic Wasserstein convergence, so Gaussian-smoothed entropy continuity~\cite[Corollary~4]{PolyanskiyWuWassersteinContinuityEntropyOuterBounds2016} yields the last term of \eqref{eq:separate-index-lower}, which evaluates to \eqref{eq:overlap-information}.
Revealing the candidate index alone similarly yields \eqref{eq:candidate-singleton-rate}.

As the tilt vanishes for uniform $q$-ary phase, $\kappa$ diverges while nearest-phase recovery succeeds whenever the incumbent block norm is positive, sending $\PhaseInfo(\kappa)/\Tcoh$ to $\PhaseOver$, \eqref{eq:overlap-information} to $\StreamRate-\PhaseRate$, and $r_{\mathsf{cand}}$ to $\StreamRate$, proving the lower bound in \eqref{eq:oblique-finite-wire-limit}.
At exact alignment, equality of the coefficient constrains only the weak stream and replaces $\OldRate$ by $\StreamRate$, giving \eqref{eq:aligned-finite-wire}.
\end{proof}

We reverse the reference helper and time-share the two masked-stream constructions to attain the limiting threshold.
\begin{proof}[Achievability for \propref{prop:finite-phase-alignment}]
Factor $\RawInc=\Xi\PhaseRep$ into its canonical representative $\PhaseRep$ modulo the $q$th roots of unity and an independent uniform data root $\Xi$.
Encode three independent submessages of rates $\StreamRate-\PhaseRate$ for the representative, $\PhaseRate$ for the rotation, and $\OldRate-\StreamRate$ for the transverse stream.
To adapt the common-plus-private state-dependent relay coding of~\cite[Theorem~1]{LiEtAlDegradedBroadcastDiamondChannelsNoncausal2013} and~\cite[Theorem~1]{PermuterEtAlMessageStateCooperationMultipleAccess2011} to our separate wires and active local array, send the shared representative index over both physical wires so its rate is charged to both budgets, while the local station coherently transmits the rotated incumbent stream on the second mode and the transverse Gaussian codeword on the first mode.
With the incumbent as reference, the incumbent wire additionally conveys the rotation index privately to reach total rate $\StreamRate$, while the candidate wire privately conveys the transverse index and the group-masked phase shift $\Xi e^{-\ii\Delta_\phi}$ modulo the cyclic group at rate $\PhaseOver$, giving candidate wire rate $\OldRate+\PhaseOver-\PhaseRate$.
Successive decoding recovers both streams and aligns the candidate block coherently across both modes to attain the ideal amplitude coefficient.
Reversing the reference places rate $r_{\mathsf{cand}}$ on the candidate wire and $\OldRate+\PhaseOver-d_{\mathsf{cand}}$ on the incumbent wire, where $d_{\mathsf{cand}}$ evaluates \eqref{eq:finite-phase-rates} at amplitude $\sqrt{2^{r_{\mathsf{cand}}}-1}$ in place of $a_2$.

At any finite oblique angle, let $\zeta\in[0,1]$ denote the fraction of time allocated to the reversed-reference corner.
Time-sharing the two reference corners at fixed $c_1>\StreamRate$ and taking the minimum with the general covering bound of \propref{prop:phase-bracket} yields the upper bound $c_{2,\mathsf{ub}}^{(q)}(\theta)$ on $\ReqWire(\theta)$ under $q$-ary phase:
\begin{align}
 c_{2,\mathsf{ub}}^{(q)}(\theta)
 &=\min\!\Bigl\{\OldRate+\frac{\PhaseInfo(\kappa)}{\Tcoh},\notag\\
 &\quad(1-\zeta)(\OldRate+\PhaseOver-\PhaseRate)+\zeta r_{\mathsf{cand}}\Bigr\},\label{eq:finite-angle-binary-upper}\\
 \zeta&=\min\!\left\{1,\,\frac{c_1-\StreamRate}{\max\{c_1-\StreamRate,\,\OldRate+\PhaseOver-d_{\mathsf{cand}}-\StreamRate\}}\right\}.\label{eq:finite-angle-time-share}
\end{align}
As the tilt vanishes, $r_{\mathsf{cand}}$ approaches $\StreamRate$ and $d_{\mathsf{cand}}$ approaches $\PhaseRate$, so \eqref{eq:finite-angle-binary-upper} converges to \eqref{eq:oblique-finite-wire-limit}.
At exact alignment, omitting the transverse message from both wires replaces $\OldRate$ by $\StreamRate$, proving \eqref{eq:aligned-finite-wire}.
\end{proof}

A wire sufficient at exact alignment still achieves a fraction of the ideal amplitude coefficient tending to one as the tilt vanishes.
Applying the aligned code at positive tilt while reducing local weak-mode amplitude by $\sqrt b\cos\theta$ cancels transverse helper leakage after common-word decoding and shifts released local power to the strong mode, achieving slope $\WeakCoeff(0)\cos\theta=\beta\WeakCoeff(\theta)$ with $\beta\to 1$ as $\theta\downarrow 0$.

\subsection{Continuously varying relative phase}

At a fixed oblique direction, a finite candidate wire attains the full ideal amplitude coefficient, while at exact alignment the coefficient stays strictly smaller than the ideal one for every finite pair of wire rates.
\begin{definition}[Continuous rotation information]\label{def:continuous-rotation}
Assume $\Delta_\phi$ is uniform on $[-\pi,\pi)$ in each independent coherence block of length $\Tcoh$, and define the continuous rotation-message rate $\PhaseRate$ and aligned deficit constant $\kT$ by
\begin{align}
 \PhaseRate&=\frac{\PhaseInfo(a_2^2)}{\Tcoh},
 &\kT&=\frac{e^{\psi(\Tcoh)}}{\pi e\Tcoh}.
 \label{eq:continuous-rotation-rate}
\end{align}
\end{definition}

\begin{lemma}[Aligned continuous-phase correlation and slope deficit]\label{lem:aligned-radial-deficit}
Under the two-powered-mode setup of \defref{def:two-powered-streams} with uniform continuous relative phase, fixed $c_1>\StreamRate$, and finite wire rates $c_1,c_2$, let $\rho_n$ denote the pooled normalized complex cross correlation between the effective weak-mode helper signals along any sequence of reliable codes at candidate strengths $b_n\downarrow 0$ whose rates approach at least $\OldRate$.
Then
\begin{align}
 \limsup_{n\to\infty}|\rho_n|&\le 1-\kT 2^{-2\Tcoh(c_1+c_2)},
 \label{eq:kT-correlation-bound}\\
 \limsup_{b\downarrow 0}\frac{\Marginal(b)}{\sqrt b}
 &\le\WeakCoeff(0)\bigl[1-\kT 2^{-2\Tcoh(c_1+c_2)}\bigr]<\WeakCoeff(0).
 \label{eq:continuous-aligned-loss}
\end{align}
\end{lemma}

We prove \lemref{lem:aligned-radial-deficit} in full in \appref{app:radial}, under average power constraints, by bounded radial truncation and determinant first variation.
Approaching the old two-stream rate optimum prevents an average-power encoder from concentrating energy onto rare blocks to quantize active phases more finely.
The effective incumbent block converges in distribution to a standard circular Gaussian vector.
Removing the radial truncation under this limiting law gives the $\psi(\Tcoh)$ term in \eqref{eq:continuous-rotation-rate}.
The exponent in \eqref{eq:kT-correlation-bound} agrees with the quadratic-distortion exponent for fixed-radius spheres and circles~\cite[Section~6.1]{RieglerEtAlLossyCompressionGeneralRandomVariables2023}.

\begin{proposition}[Continuous-phase angular cost]\label{prop:continuous-phase-alignment}
Under the two-powered-mode conditions of \defref{def:two-powered-streams}, uniform continuous relative phase, and fixed $c_1>\StreamRate$,
\begin{align}
 \ReqWire(\theta)
 &=\frac{\PhaseInfo(\kappa)}{\Tcoh}+\OldRate+\StreamRate-\PhaseRate-c_1+o(1)
 \label{eq:continuous-angular-information}\\
 &=\frac1{\Tcoh}\log_2\frac1{\sin\theta}
 +\frac1{\Tcoh}\log_2\frac{\mu_2}{\mu_1}\nonumber\\
 &\quad{}+\frac{\ln(4\pi/e)+\psi(\Tcoh)}{2\Tcoh\ln2}
 +\OldRate+\StreamRate-\PhaseRate-c_1+o(1).
 \label{eq:continuous-angular-expansion}
\end{align}
This expansion holds as $\theta\downarrow0$ after the weak-strength limit, whereas at exact alignment every finite wire pair incurs the strict slope loss \eqref{eq:continuous-aligned-loss}.
\end{proposition}

Halving sufficiently small spatial separation requires one additional wire bit per coherence block to attain the entire ideal amplitude coefficient.
At fixed $c_1$ and $\Tcoh$, the constant terms in \eqref{eq:continuous-angular-expansion} cancel when we halve $\sin\theta$, leaving an increase of $1+o(1)$ bits in $\Tcoh\,\ReqWire(\theta)$.

The converse charges noisy phase information and index dependence, while a data-bearing rotation and conditional satellite code attain the same asymptote.
\begin{proof}[Proof of \propref{prop:continuous-phase-alignment}]
Continuity of $\PhaseInfo$ at $a_2^2$ sends the overlap term \eqref{eq:overlap-information} to $\StreamRate-\PhaseRate$ as $\alpha\downarrow 0$, establishing the lower bound in \eqref{eq:continuous-angular-information}.

For achievability, write $\RawInc=\Xi\PhaseRep$ with the first nonzero coordinate of $\PhaseRep$ real and positive, so $\Xi$ is uniform on the unit circle and independent of $\PhaseRep$.
To emulate the common link in~\cite[Theorem~1]{LiEtAlDegradedBroadcastDiamondChannelsNoncausal2013}, send the representative index on both wires and the rotation index only to the incumbent.
For each representative codeword and transverse message, draw a list of independent satellite words from the block product of $P_{\RawCand\mid\PhaseRep}$ in \eqref{eq:ideal-raw-candidate}, averaging over $\Xi$ and $\Delta_\phi$.
The station selects a word jointly typical with the representative, rotation and state~\cite{ElGamalVanDerMeulenProofMartonsCodingTheorem1981},~\cite[Lemma~8.1]{ElGamalKimNetworkInformationTheory2011}, then synthesizes the transverse waveform $\GaussZ=(e^{\ii\Delta_\phi}\RawCand-\beta\RawInc)/\alpha$.
Since $\Xi e^{-\ii\Delta_\phi}$ is uniform, projection onto $\PhaseRep$ gives the covering cost $I(\RawCand\msep\Xi,\Delta_\phi\mid\PhaseRep)=\PhaseInfo(\kappa)$ per block.
After decoding the representative and rotation, the receiver tests the satellites against both decoded words, the state and the output.
By the chain rule, the packing exponent per word in an incorrect list exceeds the covering cost by the mutual information between the satellite and output given the decoded words and state.
Thus successive decoding attains the two-stream Gaussian rate with vanishing backoff at fixed $b$.
As $b\downarrow0$, the representative, rotation and transverse rates tend to $\StreamRate-\PhaseRate$, $\PhaseRate$ and $\OldRate-\StreamRate$ in that order.
Sending the transverse message and list position to the candidate gives limiting wire rates $(\StreamRate,R_{\mathsf{cov}}-\PhaseRate)$ with $R_{\mathsf{cov}}=\OldRate+\PhaseInfo(\kappa)/\Tcoh$.
Reversing the reference gives $(R_{\mathsf{cov}}-d_{\mathsf{cand}},r_{\mathsf{cand}})$ with $d_{\mathsf{cand}}=\PhaseInfo(2^{r_{\mathsf{cand}}}-1)/\Tcoh$.
Time sharing with vanishing slack and a reversed fraction of at most one gives
\begin{align}
 \ReqWire(\theta)&\le R_{\mathsf{cov}}-\PhaseRate
 -(c_1-\StreamRate)\frac{R_{\mathsf{cov}}-\PhaseRate-r_{\mathsf{cand}}}
 {\max\{c_1-\StreamRate,R_{\mathsf{cov}}-d_{\mathsf{cand}}-\StreamRate\}}.
 \label{eq:continuous-corner-interpolation}
\end{align}
The ratio of rate differences in \eqref{eq:continuous-corner-interpolation} tends to one as $R_{\mathsf{cov}}$ diverges, proving \eqref{eq:continuous-angular-information}.

For the high-SNR constant in \eqref{eq:continuous-angular-expansion}, a constant-envelope scalar phasor at deterministic SNR $v$ has phase-term approximation $\frac12\log_2(4\pi v/e)$~\cite[Section~III-B, Eq.~(25)]{GoebelEtAlCalculationMutualInformationPartially2011}.
For the full complex observation $\sqrt v\,e^{-\ii\Delta_\phi}+N$, circular symmetry expresses mutual information through radial entropy and expected log-radius: as $v\to\infty$, the centered Rician radius converges to a variance-$1/2$ real Gaussian of differential entropy $\frac12\log_2(\pi e)$ while expected log-radius is $\frac12\log_2 v+o(1)$, giving $\frac12\log_2(4\pi v/e)+o(1)$.
Subtracting $\frac12\log_2(1+v)$ leaves a bounded continuous remainder on $[0,\infty)$, and dominated convergence at $v=\kappa\Gamma_{\Tcoh}$ using $\EE[\ln\Gamma_{\Tcoh}]=\psi(\Tcoh)$ yields
\begin{align}
 \PhaseInfo(\kappa)
 &=\frac{\ln\kappa+\ln(4\pi/e)+\psi(\Tcoh)}{2\ln2}+o(1).
 \label{eq:phase-information-asymptote}
\end{align}
Substituting $\sqrt\kappa=(\mu_2/\mu_1)\cot\theta$ proves \eqref{eq:continuous-angular-expansion}, while \lemref{lem:aligned-radial-deficit} gives \eqref{eq:continuous-aligned-loss}.
\end{proof}

\subsection{Other phase laws}

Under two powered local streams, partial incumbent wire use, and any independent block-phase law, the upper and lower bounds on the candidate wire rate for the full ideal amplitude coefficient differ by at most the incumbent wire rate.
\begin{proposition}[General phase-law bracket]\label{prop:phase-bracket}
Under the two-powered-mode conditions of \defref{def:two-powered-streams} with $c_1>\StreamRate$ and any block-IID relative-phase law, every oblique angle $\theta\in(0,\pi/2]$ satisfies
\begin{align}
 &\max\!\Bigl\{r_{\mathsf{cand}},\,\Bigl[\OldRate+\frac{\PhaseInfo(\kappa)}{\Tcoh}-c_1\Bigr]_+\Bigr\}\notag\\
 &\qquad\le\ReqWire(\theta)\le\OldRate+\frac{\PhaseInfo(\kappa)}{\Tcoh}.
 \label{eq:general-phase-bracket}
\end{align}
If $c_1>\OldRate+\PhaseInfo(\kappa)/\Tcoh$, then $\ReqWire(\theta)$ equals $r_{\mathsf{cand}}$, and at orthogonality it equals $\log_2(1+a_1^2)$ for every $c_1>\StreamRate$.
\end{proposition}
\begin{proof}
Combining \eqref{eq:separate-index-lower}, after dropping the nonnegative overlap term, with \eqref{eq:candidate-singleton-rate} proves the lower bound.
For the upper bound, emulate the common link in~\cite[Theorem~1]{LiEtAlDegradedBroadcastDiamondChannelsNoncausal2013} by sending the incumbent index on both wires.
For each incumbent codeword and transverse message, draw a satellite list from the block product of the phase-averaged $P_{\RawCand\mid\RawInc}$.
The station selects a word jointly typical with the incumbent and state~\cite{ElGamalVanDerMeulenProofMartonsCodingTheorem1981},~\cite[Lemma~8.1]{ElGamalKimNetworkInformationTheory2011} before recovering $\GaussZ$ from \eqref{eq:ideal-raw-candidate}.
Conditional covering costs $I(\RawCand\msep\Delta_\phi\mid\RawInc)=\PhaseInfo(\kappa)$ per block.
With successive decoding as in \propref{prop:continuous-phase-alignment}, the incumbent index, transverse message and list position cost $\StreamRate$, $\OldRate-\StreamRate$ and $\PhaseInfo(\kappa)/\Tcoh$ per use in the limit.
When $c_1$ exceeds that upper bound, reversing the two wire roles places only the candidate's common word of rate $r_{\mathsf{cand}}$ on the candidate wire, and at orthogonality independent mode words achieve $r_{\mathsf{cand}}=\log_2(1+a_1^2)$ with zero phase covering.
\end{proof}

\begin{figure*}[!t]
 \centering
 \includegraphics[width=\textwidth]{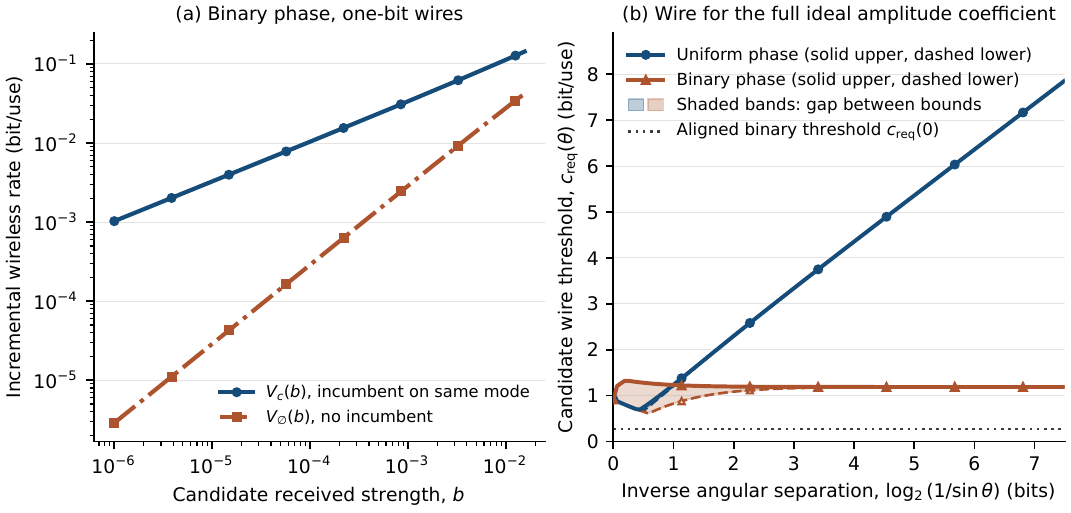}
 \caption{Incremental wireless rate $\Marginal$ versus candidate received strength $b$ in (a), and candidate wire rate $\ReqWire(\theta)$ required for the full ideal amplitude coefficient $\WeakCoeff(\theta)$ in (b), where $\theta$ is the candidate angle from the incumbent mode.
 Both panels use local singular values $1$ and $1/2$, local power $1$, incumbent amplitude $1/4$ on the weaker mode, $\Tcoh=1$, and $c_1=1$.
 (a)~Exact incremental rates from \exref{ex:binary-weak} over $10^{-6}\le b\le 1/64$ with one-bit wires and equiprobable binary phase, where installing the incumbent activates the second mode and raises small-$b$ scaling from order $b$ (dash-dot squares) to order $\sqrt b$ (solid circles).
 (b)~Necessary lower bounds from \eqref{eq:separate-index-lower}--\eqref{eq:candidate-singleton-rate} (dashed, open markers) and sufficient upper bounds from \eqref{eq:finite-angle-binary-upper}, \eqref{eq:continuous-corner-interpolation}, and \eqref{eq:general-phase-bracket} (solid, filled markers drawn over open markers where bounds meet) versus inverse angular separation $\log_2(1/\sin\theta)$ in bits under uniform continuous phase (circles) and binary phase (triangles), evaluated with $2^{15}$ scrambled Sobol draws (quasi-Monte Carlo convergence estimate smaller than $2.2\times 10^{-4}$ bit/use).
 Color-matched shaded bands mark the finite-angle gap between each pair of bounds, with the uniform-phase gap at most $0.026$ bit/use for $\log_2(1/\sin\theta)\ge 1$ and smaller than $1.2\times10^{-3}$ bit/use for $\log_2(1/\sin\theta)\ge 3$.
 Under binary phase, the required wire rate stays bounded as $\theta$ shrinks while exceeding the aligned binary threshold \eqref{eq:aligned-finite-wire} (horizontal dotted line), whereas under uniform continuous phase it grows by about one bit for each halving of $\sin\theta$.}
 \label{fig:partial-wire-marginal}
\end{figure*}

Evaluated necessary and sufficient curves contrast bounded binary-phase wire cost against logarithmic continuous-phase growth across finite oblique angles.
In \figref{fig:partial-wire-marginal}(b), plotted versus inverse angular separation $\log_2(1/\sin\theta)$ in bits, dashed lower curves take the maximum of $r_{\mathsf{cand}}$ in \eqref{eq:candidate-singleton-rate} and the sum bound \eqref{eq:separate-index-lower}--\eqref{eq:overlap-information}, whereas solid upper curves evaluate \eqref{eq:finite-angle-binary-upper} for binary phase and the minimum of \eqref{eq:general-phase-bracket} with \eqref{eq:continuous-corner-interpolation} for uniform continuous phase.
For $0<\log_2(1/\sin\theta)<1$, the binary-phase upper bound \eqref{eq:finite-angle-binary-upper} exceeds both uniform-phase bounds until crossing near $\log_2(1/\sin\theta)\approx1$.
All bounds meet at orthogonality.
The upper bound \eqref{eq:finite-angle-binary-upper} interpolates with the exact phase-masking corner $\OldRate+\PhaseOver-\PhaseRate$.
Because the binary-phase threshold is only bracketed within its shaded band, ordering sufficient bounds does not order $\ReqWire(\theta)$.
Comparing $2^{15}$ scrambled Sobol draws (seed $7783$) against $2^{17}$-point and independent-seed runs gives a quasi-Monte Carlo convergence estimate smaller than $2.2\times 10^{-4}$ bit/use across all $120$ angles, and the binary-phase band narrows from about $0.002$ bit/use at $\log_2(1/\sin\theta)=5.04$ to the Sobol variation level by $6.43$.
\section{Controlled antenna-value comparisons}\label{sec:examples}

Three controlled installations isolate how an incumbent helper, a phase alphabet, and helper correlation alter a candidate antenna's incremental rate under fixed budgets.
In this section, we evaluate weak-strength scaling and a deterministic-phase nondiagonal-channel threshold jump, and examine how candidate direction changes whether the incremental rate reaches a prescribed finite-strength target and how channel-column parameters relate to physical placement.

\begin{table*}[!t]
 \centering
 \caption{Two-mode weak-helper parameters and deterministic nondiagonal-channel near-alignment wire thresholds, where $\sigma_1,\sigma_2$ are the local singular values, $\Pb$ is local trace power, $a$ is incumbent received amplitude, $\Tcoh$ is coherence length, $\StreamRate$ is the incumbent-mode rate, $\OldRate$ is the two-stream rate with the incumbent installed, and all rates and wire thresholds are in bits per complex channel use.}
 \label{tab:alignment-jump}
 \begin{tabular}{lccccccc}
  \hline
  Installation & $\sigma_1$ & $\sigma_2$ & $\Pb$ & $a$ & $\Tcoh$ & $c_1$ (bit/use) & Relative phase\\
  \hline
  \figref{fig:partial-wire-marginal}(a) weak-strength sweep & $1$ & $1/2$ & $1$ & $1/4$ & $1$ & $1$ & Equiprobable binary\\
  \figref{fig:partial-wire-marginal}(b) near-alignment wire bounds & $1$ & $1/2$ & $1$ & $1/4$ & $1$ & $1$ & Binary or uniform circle\\
  Nondiagonal channel \eqref{eq:dense-alignment-example} & $1$ & $1/2$ & $5/4$ & $3/4$ & $1$ & $1.5$ or $2$ & Constant known phase\\
  \hline
 \end{tabular}
 \par\smallskip
 \begin{tabular}{lcccc}
  \hline
  Nondiagonal-channel incumbent wire & $\StreamRate$ & $\OldRate$ & Aligned threshold $\ReqWire(0)$ & Positive-tilt limit $\lim_{\theta\downarrow0,\,\theta>0}\ReqWire(\theta)$\\
  \hline
  $c_1=1.5$ bit/use & $1$ & $2$ & $1$ & $1.5$\\
  $c_1=2$ bit/use & $1$ & $2$ & $1$ & $1$\\
  \hline
 \end{tabular}
\end{table*}

\subsection{Weak strength and near alignment}

With fixed one-bit wires, an incumbent activates a previously unused local mode and changes the candidate's gain from received-power order to received-amplitude order.
\begin{example}[Binary-phase weak helper]\label{ex:binary-weak}
\tabref{tab:alignment-jump} lists the two-mode parameters for \figref{fig:partial-wire-marginal}(a), where both helpers are parallel to the weaker local mode under unit transmit power limits and equiprobable binary relative phase.
Let $\OldTot(y)$ denote the optimized cooperative wireless rate when combined helper amplitude $y$ acts on the weaker mode, and let $V_{\varnothing}(b)$ denote the incremental rate of the solitary candidate without the incumbent.
Across $0\le b\le1/64$, the weaker-mode message rate stays less than one half bit per use, so the separate one-bit wires convey that common message alongside one half bit per wire of binary phase instructions and attain the cooperative Gaussian benchmark.
The solitary candidate likewise fits its common word inside its one-bit wire.
Every point in \figref{fig:partial-wire-marginal}(a) reoptimizes the local power split independently under the same local power, candidate power limit, candidate wire, and binary phase law, confirming \propref{prop:powered-direction}:
\begin{align}
 \OldTot(y)&=\max_{0\le x\le1}\log_2\!\bigl[(2-x)\bigl(1+(y+\sqrt x/2)^2\bigr)\bigr],
 \label{eq:example-cooperative-rate}\\
 \Marginal(b)&=\OldTot(1/4+\sqrt b)-\OldTot(1/4)\nonumber\\
 &=\OldTot'(1/4)\sqrt b+o(\sqrt b),
 \label{eq:example-incumbent-gain}\\
 V_{\varnothing}(b)&=\OldTot(\sqrt b)-\OldTot(0)=\frac{2b}{\ln2}+o(b),
 \label{eq:example-solitary-gain}
\end{align}
for $0\le b\le1/64$, where $\OldTot'(1/4)\approx1.02644$.
\end{example}

In the deterministic-phase nondiagonal example, the full-coefficient threshold rises from one bit at alignment to a one-and-a-half-bit positive-angle limit.
\begin{example}[Nondiagonal local channel]\label{ex:dense-array}
For a local channel whose entries are all nonzero, the local channel matrix and the unit-power incumbent spatial column are
\begin{align}
 \Hb&=\begin{bmatrix}3/4&1/4\\1/4&3/4\end{bmatrix},\qquad
 \bh_1=\frac{3}{4\sqrt2}\begin{bmatrix}1\\-1\end{bmatrix}.
 \label{eq:dense-alignment-example}
\end{align}
Every entry of $\Hb$ and $\bh_1$ in \eqref{eq:dense-alignment-example} is nonzero, with singular values $1$ and $1/2$, incumbent received amplitude $3/4$ along the weaker singular direction, and $\Pb=5/4$.
Optimal local allocation places power $1/4$ on the incumbent mode and $1$ on the strong mode, giving unit received amplitude on both modes, $\StreamRate=1$ bit/use, and $\OldRate=2$ bit/use.
Applying \propref{prop:finite-phase-alignment} under constant known phase yields the two bottom rows of \tabref{tab:alignment-jump}.
At $c_1=1.5$, the threshold jumps from $1$ bit/use at alignment to $1.5$ bit/use for vanishing positive tilt, while raising the incumbent wire to $c_1=2$ removes the jump.
At $c_1=1.5$, a candidate wire of rate $c_2=1$ still achieves a fraction of the ideal amplitude coefficient tending to one as $\theta\downarrow0$.
\end{example}

\begin{table}[!t]
 \centering
 \caption{Outward-rounded interval enclosures on the unrestricted capacity increment in \figref{fig:correlation}(a) at $b=2$. Each printed midpoint plus or minus its half-width strictly encloses the exact value.}
 \label{tab:finite-strength-angles}
 \begin{tabular}{@{}lcc@{}}
  \hline
  Landmark ($\varphi$ from strong mode) & Midpoint & Half-width\\
  \hline
  Lower $0.98$-bit crossing (deg) & $29.808387$ & $\le 10^{-6}$\\
  Switch $\varphi_1$ to $3$-cut branch (deg) & $31.914003$ & $\le 10^{-6}$\\
  Global-peak angle $\varphi_*$ (deg) & $43.400$ & $\le 2.1\times10^{-3}$\\
  Switch $\varphi_2$ to \thmref{thm:finite-capacity} (deg) & $50.129769$ & $\le 10^{-6}$\\
  Upper $0.98$-bit crossing (deg) & $59.510849$ & $\le 10^{-6}$\\
  Maximum increment (bit/use) & $0.986790791$ & $\le 2\times10^{-9}$\\
  Collinear value at $90^\circ$ (bit/use) & $0.969195892$ & $\le 4\times10^{-9}$\\
  \hline
 \end{tabular}
\end{table}

\subsection{Target incremental rate and physical placement}

At fixed powers, wire rates, and candidate received strength, changing only the candidate direction can reverse whether the incremental rate reaches a prescribed target.
In \figref{fig:correlation}(a) at strength two with one-bit wires, a $0.98$-bit/use target requires capturing $98\%$ of the candidate's wire capacity, a level unattainable at either $0^\circ$ or $90^\circ$.
The unrestricted capacity increment meets the $0.98$-bit/use target precisely between $29.808^\circ$ and $59.511^\circ$ and reaches its maximum near $43.400^\circ$, where $\varphi$ is measured from the strong local mode and $\theta=90^\circ-\varphi$ in \secref{sec:alignment} is measured from the weak-mode incumbent.

We computed candidate primal--dual witnesses in Python with SciPy Brent root finding and sequential least-squares programming, verifying them in $38$-decimal-digit outward-rounded interval arithmetic (\texttt{decimal} and \texttt{mpmath}, with SymPy rational checks) through interval Krawczyk contraction and affine global-support bounds.
Across $\varphi\in[0^\circ,90^\circ]$ at $b=2$, the enclosure covers $345$ outer tiles on $[0^\circ,31^\circ]$ and $[52^\circ,90^\circ]$.
It also covers $125$ strips of half-width $0.02^\circ$ on $[31^\circ,33^\circ]$ and $[49^\circ,52^\circ]$.
For each strip, we added $2\operatorname{arsinh}(\sqrt{2}\sin(0.01^\circ))/\ln 2$ bit/use to the midpoint upper bound to account for angular variation.
All $125$ upper bounds are less than $0.98628$ bit/use, whereas the increment exceeds $0.98679$ bit/use at $\varphi=43.39998^\circ$.
The central arc has $248$ derivative-sign tiles.
The $156$ strictly rising tiles for $\varphi<\varphi_*$ and $92$ strictly falling tiles for $\varphi>\varphi_*$ confine every global maximizer between $43.39798^\circ$ and $43.40198^\circ$.

Physical placement requires a propagation model that maps antenna locations to channel columns.
The receive-mode coordinates used in our examples parameterize spatial directions and received strengths without fixing path-loss exponents, carrier wavelengths, or inter-element spacings.
A deployment study must compute the local matrix and helper columns from the electromagnetic geometry, retain the induced path losses and block phases, and apply the capacity and incremental-rate tests under the fixed power and wire budgets.
\section{Conclusion}\label{sec:conclusion}

For two-helper MIMO channels with an operating local array and separate finite-rate wires, we matched correlated Gaussian covering to a degraded scalar-projection converse that retains transverse vector output information.
At interior two-cut operating points, proving capacity reduces to solving three scalar equations and checking positive definite private received covariance and two individual-wire inequalities.
With its active-singleton and independent-helper extensions, the projected converse establishes capacity on the adjacent branches and shows on an exact noncollinear MIMO example that capacity can lie strictly under the ordinary cut-set bound at finite strength.
When incumbent-only capacity is less than local-only capacity plus the incumbent wire rate, positive received signal variance along the candidate direction characterizes amplitude-order gain.
Any positive candidate wire guarantees at least $\sqrt{1-2^{-c}}$ of the ideal amplitude coefficient.
Subset margins determine when every new wired bit is delivered under incumbent saturation.
With two powered modes and $c_1>\StreamRate$, the wire cost of full reinforcement can jump at alignment under uniform finite cyclic phases.
Under uniform continuous phase, the cost diverges logarithmically near alignment with an explicit digamma offset.

A general characterization at intermediate wire budgets would extend the finite-strength capacity certificates and the weak-helper design laws.
Operating points where local private received covariance becomes rank-deficient or where both individual-wire cuts bind simultaneously under positive helper correlation remain open, as does the finite-angle wire gap away from alignment in \propref{prop:phase-bracket}.
Independent helper messages, receive-side helper observations, and free phase knowledge at the helpers define distinct encoder models outside our comparisons.
Coupling these channel-column criteria with site-specific propagation models is a natural next step for physical antenna placement.
\appendices

\section{Average-power wringing and vector subset converse}\label{app:wringing}

We establish the vector subset inequality for saturated incumbents under separate average node power constraints, invoked by \propref{prop:full-wire} under~\eqref{eq:node-powers}.

\begin{lemma}[Vector subset converse at wire saturation]\label{lem:appendix-wringing}
Consider the multi-helper channel of \defref{def:wire-fraction} with a finite helper set $\mathcal M$ of cardinality $M$ having separate wire rates $c_i>0$ and power-scaled columns $\bg_i\in\CC^{\Nr}$.
Suppose a sequence of admissible $(n,R_n)$ codes achieves $R_n\to\Cl+\sum_{i\in\mathcal M}c_i$.
Then every subset $\mathcal D\subseteq\mathcal M$ satisfies
\begin{align}
 \sum_{i\in\mathcal D}c_i&\le\log_2\frac{\det(\NoisyOld+\SubsetSignal)}{\det\NoisyOld},
 \label{eq:appendix-subset-target}
\end{align}
where $\NoisyOld=\Id+\Hb\bQ_{\mathrm{b},0}\Hb^*$ and $\SubsetSignal=\sum_{i\in\mathcal D}\bg_i\bg_i^*$.
\end{lemma}
\begin{proof}
Let $S$ collect the full state sequence and all installed seeds.
Revealing all helper indices $J_{\mathcal M}$ alongside $\yv^n$ through Fano's inequality gives $\epsilon_n\to0$ such that
\begin{align}
 n(R_n-\epsilon_n)
 &\le H(J_{\mathcal M}\mid S)+h(\yv^n\mid J_{\mathcal M},S)-h(\bz^n)\notag\\
 &\le n\sum_{i\in\mathcal M}c_i-I_{\mathsf{tot}}(J_{\mathcal M}\mid S)\notag\\
 &\quad+n\log_2\det(\Id+\Hb\overline{\bQ}_{\mathrm{b}\mid\mathcal M,n}\Hb^*),
 \label{eq:appendix-saturation-pin}
\end{align}
where $I_{\mathsf{tot}}(J_{\mathcal M}\mid S)=\sum_{i\in\mathcal M}H(J_i\mid S)-H(J_{\mathcal M}\mid S)\ge0$ and $\overline{\bQ}_{\mathrm{b}\mid\mathcal M,n}=\frac1n\sum_{j=1}^n\EE[\mathrm{Cov}(\xb[j]\mid J_{\mathcal M},S)]$.
By the law of total second moment and~\eqref{eq:node-powers},
\begin{align}
 &\tr\overline{\bQ}_{\mathrm{b}\mid\mathcal M,n}
 +\frac1n\sum_{j=1}^n\EE\bigl\|\EE[\xb[j]\mid J_{\mathcal M},S]\bigr\|^2\notag\\
 &\qquad=\frac1n\sum_{j=1}^n\EE\|\xb[j]\|^2\le\Pb.
 \label{eq:appendix-local-trace-split}
\end{align}
Because $\Hb$ has full row rank, $\log_2\det(\Id+\Hb\bQ\Hb^*)$ is strictly increasing in trace cap $\Pb$ and has unique received maximizer $\Hb\bQ_{\mathrm{b},0}\Hb^*$ over $\{\bQ\succeq\mathbf 0:\tr\bQ\le\Pb\}$.
Convergence of $R_n$ to $\Cl+\sum_{i\in\mathcal M}c_i$ in~\eqref{eq:appendix-saturation-pin} therefore forces $H(J_i\mid S)/n\to c_i$, $I_{\mathsf{tot}}(J_{\mathcal M}\mid S)=o(n)$, $\Hb\overline{\bQ}_{\mathrm{b}\mid\mathcal M,n}\Hb^*\to\Hb\bQ_{\mathrm{b},0}\Hb^*$, and $\tr\overline{\bQ}_{\mathrm{b}\mid\mathcal M,n}\to\Pb$, which drives $\frac1n\sum_{j=1}^n\EE\|\EE[\xb[j]\mid J_{\mathcal M},S]\|^2\to0$ by~\eqref{eq:appendix-local-trace-split}.

Fix a nonempty subset $\mathcal D\subseteq\mathcal M$ with complement $\mathcal D^{\mathrm c}=\mathcal M\setminus\mathcal D$, clipping radius $L>1$, and grid step $d\in(0,1)$.
For each $i\in\mathcal D$ separately, clip and round $A_i[j]$ using only helper $i$'s own magnitude: when $|A_i[j]|\le L$, round its real and imaginary parts toward zero onto a uniform grid of step $d$ to form $\widetilde A_i[j]$ over an alphabet of size $K_{L,d}\le(2\lceil L/d\rceil+1)^2$ with $|\widetilde A_i[j]|\le L$ and $|A_i[j]-\widetilde A_i[j]|\le\sqrt2\,d$; when $|A_i[j]|>L$, set $\widetilde A_i[j]=0$.
Because $\widetilde A_i^n$ is a deterministic function of $(J_i,S)$ alone, data processing and nonnegativity of conditional total correlation across $\mathcal D^{\mathrm c}$ give
\begin{align}
 &\sum_{i\in\mathcal D}H(\widetilde A_i^n\mid J_{\mathcal D^{\mathrm c}},S)
 -H(\widetilde A_{\mathcal D}^n\mid J_{\mathcal D^{\mathrm c}},S)\notag\\
 &\qquad\le\sum_{i\in\mathcal D}H(J_i\mid J_{\mathcal D^{\mathrm c}},S)
 -H(J_{\mathcal D}\mid J_{\mathcal D^{\mathrm c}},S)\notag\\
 &\qquad\le I_{\mathsf{tot}}(J_{\mathcal M}\mid S)=\sigma_n=o(n).
 \label{eq:appendix-clipped-dependence}
\end{align}
Set $q_n=\max\{1,\lfloor\sqrt{n\sigma_n}\rfloor\}$, so both $\sigma_n/q_n\to0$ and $q_n/n\to0$.
Applying the wringing lemma~\cite{DueckStrongConverseCodingTheoremMultipleAccess1981,AhlswedeElementaryProofStrongConverseTheorem1982},~\cite[Lemma~1]{SaeediBidokhtiKramerApplicationWringingLemmaMultipleAccess2014},~\cite[Lemma~2]{FongTanProofStrongConverseTheoremGaussian2016} across the $|\mathcal D|-1$ bipartitions of $\mathcal D$ yields $m_n\le(|\mathcal D|-1)q_n$ coordinates $t_1,\dots,t_{m_n}$.
Defining $\mathcal G_n=(\widetilde A_{\mathcal D}[t_1,\dots,t_{m_n}],J_{\mathcal D^{\mathrm c}},S)$, which is a sub-$\sigma$-algebra of $\sigma(J_{\mathcal M},S)$, every use $j$ has conditional total correlation at most $(|\mathcal D|-1)\sigma_n/q_n=o(1)$.
Charging the joint entropy of those $m_n$ discrete coordinates once at the block level gives $\delta_n\to0$ such that
\begin{align}
 n\Bigl(\sum_{i\in\mathcal D}c_i+\Cl-\delta_n\Bigr)
 &\le\sum_{j=1}^n\bigl[h(\yv[j]\mid\mathcal G_n)-\Nr\log_2(\pi e)\bigr]\notag\\
 &\quad+m_n|\mathcal D|\log_2 K_{L,d},
 \label{eq:appendix-subset-fano}
\end{align}
where $(m_n|\mathcal D|\log_2 K_{L,d})/n=o(1)$ at fixed $(L,d)$.

Let $B_j=\mathbf 1\{\max_{i\in\mathcal D}|A_i[j]|>L\}$ indicate the helper tail event, whose use-averaged probability satisfies $\bar p_L=\frac1n\sum_{j=1}^n\Pr(B_j=1)\le|\mathcal D|/L^2$ by Markov's inequality.
Write $\bs_j=\Hb\xb[j]+\sum_{i\in\mathcal D}\bg_i A_i[j]$ and $\widetilde{\bs}_j=\Hb\xb[j]+\sum_{i\in\mathcal D}\bg_i\widetilde A_i[j]$, since $\sum_{i\in\mathcal D^{\mathrm c}}\bg_i A_i[j]$ is fixed by $\mathcal G_n$.
Because $(B_j,\mathcal G_n)$ is independent of $\bz[j]\sim\mathcal{CN}(\mathbf 0,\Id_{\Nr})$, expanding $h(\yv[j],B_j\mid\mathcal G_n)$ and bounding the $B_j=1$ branch through $v_{\mathsf{tot}}=(|\mathcal D|+1)(\|\Hb\|_{\mathsf{op}}^2\Pb+\sum_{i\in\mathcal D}\|\bg_i\|^2)$ yields
\begin{align}
 &\frac1n\sum_{j=1}^n\bigl[h(\yv[j]\mid\mathcal G_n)-\Nr\log_2(\pi e)\bigr]\notag\\
 &\qquad\le\log_2\det\!\left(\Id+\frac1n\sum_{j=1}^n\EE\bigl[p_{j,0}(\mathcal G_n)\,\mathrm{Cov}(\bs_j\mid\mathcal G_n,B_j=0)\bigr]\right)\notag\\
 &\qquad\quad+h_2(\bar p_L)+\bar p_L\Nr\log_2\!\left(1+\frac{v_{\mathsf{tot}}}{\bar p_L\Nr}\right),
 \label{eq:appendix-tail-split}
\end{align}
where $p_{j,0}(\mathcal G_n)=\Pr(B_j=0\mid\mathcal G_n)$ and $h_2$ is binary entropy.
On $B_j=0$, $\|\bs_j-\widetilde{\bs}_j\|\le\sqrt2\,d\,u_{\mathcal D}$ with $u_{\mathcal D}=\sum_{i\in\mathcal D}\|\bg_i\|$, so Cauchy--Schwarz $(\ba+\bb)(\ba+\bb)^*\preceq(1+d)\ba\ba^*+(1+d^{-1})\bb\bb^*$ and the law of total covariance across $B_j$ given $\mathcal G_n$ yield the first-order rounding bound
\begin{align}
 &p_{j,0}(\mathcal G_n)\,\mathrm{Cov}(\bs_j\mid\mathcal G_n,B_j=0)\notag\\
 &\qquad\preceq(1+d)\,p_{j,0}(\mathcal G_n)\,\mathrm{Cov}(\widetilde{\bs}_j\mid\mathcal G_n,B_j=0)
  +2d(1+d)u_{\mathcal D}^2\Id\notag\\
 &\qquad\preceq(1+d)\,\mathrm{Cov}(\widetilde{\bs}_j\mid\mathcal G_n)
  +2d(1+d)u_{\mathcal D}^2\Id.
 \label{eq:appendix-first-order-rounding}
\end{align}

Averaging the conditional covariance of $\widetilde{\bs}_j$ given $\mathcal G_n$ across uses, the local block is bounded by the pooled second moment and converges to $\Hb\bQ_{\mathrm{b},0}\Hb^*$ by~\eqref{eq:appendix-local-trace-split}, while each helper variance is at most one.
Since $\widetilde A_i[j]$ is fixed by $(J_{\mathcal M},S)$ and $\mathcal G_n$ is coarser than $(J_{\mathcal M},S)$, the tower property and Cauchy--Schwarz send the local--helper conditional cross covariance to zero by~\eqref{eq:appendix-local-trace-split}.
For distinct $i,k\in\mathcal D$, Pinsker's inequality gives expected variational distance $\epsilon''_n=O((\sigma_n/q_n)^{1/2})=o(1)$ from the conditional product marginal, bounding their conditional cross covariance by $2L^2\epsilon''_n\to0$.
Passing to $n\to\infty$ at fixed $(L,d)$ gives
\begin{align}
 \sum_{i\in\mathcal D}c_i+\Cl
 &\le\log_2\det\!\Bigl(\bigl[1+2d(1+d)u_{\mathcal D}^2\bigr]\Id
 +(1+d)(\Hb\bQ_{\mathrm{b},0}\Hb^*+\SubsetSignal)\Bigr)\notag\\
 &\quad+h_2(\bar p_L)+\bar p_L\Nr\log_2\!\left(1+\frac{v_{\mathsf{tot}}}{\bar p_L\Nr}\right)
 \label{eq:appendix-post-wringing}
\end{align}
at $\bar p_L=|\mathcal D|/L^2$.
Sending $d\downarrow0$ first and $L\to\infty$ second drives the residual terms to zero, and subtracting $\Cl=\log_2\det\NoisyOld$ proves~\eqref{eq:appendix-subset-target}.
\end{proof}

\section{Near-optimal radial pinning and aligned correlation deficit}\label{app:radial}

We establish the aligned radial-deficit bound under separate average node power constraints, completing the proof of \lemref{lem:aligned-radial-deficit} under~\eqref{eq:node-powers}.

\begin{proof}[Proof of \lemref{lem:aligned-radial-deficit}]
Take any sequence of reliable $(n,R_n)$ codes with $n=m_{\mathsf{blk}}\Tcoh$ at candidate strengths $b\downarrow0$ parallel to the weak mode under block-IID uniform relative phases on $[-\pi,\pi)$ satisfying $R_n\ge\OldRate-o(1)$.
Draw a coherence block index $M_{\mathsf{blk}}$ uniformly from $\{1,\dots,m_{\mathsf{blk}}\}$, let $\Delta_\phi$ denote the relative phase in block $M_{\mathsf{blk}}$, and write $\bA_i^{\Tcoh}$ for the phase-rotated normalized block of helper~$i$ in block $M_{\mathsf{blk}}$, $\bX_i^{\Tcoh}$ for its unrotated raw block, and $\bX_{\mathrm{b},2}^{\Tcoh}$ for the local transmit block on mode~$2$, so $\EE\|\bA_i^{\Tcoh}\|^2/\Tcoh\le1$.
Let $x\in[0,\Pb]$ denote the pooled local power on mode~$2$.

Fano's inequality given $\Phi^n,\Omega$, the entropy chain rule across blocks and the Gaussian entropy bound $\log_2(\pi e v)$ at second moment $v$ give
\begin{align}
 R_n&\le\log_2\bigl(1+\sigma_1^2(\Pb-x)\bigr)\notag\\
 &\quad+\log_2\bigl(1+(a+\sigma_2\sqrt x+\sqrt b)^2\bigr)+\epsilon_n.
 \label{eq:appendix-old-pin}
\end{align}
Because $R_n\ge\OldRate-o(1)$ and $\LocalSplit$ uniquely maximizes~\eqref{eq:alignment-local-split}, $x$ converges to $\LocalSplit$, $\EE\|\bA_1^{\Tcoh}\|^2/\Tcoh$ converges to one, $\EE\|\bX_{\mathrm{b},2}^{\Tcoh}-\sqrt{\LocalSplit}\,\bA_1^{\Tcoh}\|^2/\Tcoh$ vanishes, and the per-block relative entropy between the mode-$2$ output and $\mathcal{CN}(\mathbf 0,(1+a_2^2)\Id_{\Tcoh})$ vanishes.
Since the candidate contribution $\sqrt b\,\bA_2^{\Tcoh}$ vanishes in mean square, Pinsker's inequality and Gaussian deconvolution imply weak convergence of $\bA_1^{\Tcoh}$ to $\mathcal{CN}(\mathbf 0,\Id_{\Tcoh})$ as $b\downarrow0$, so $\varrho=\|\bX_1^{\Tcoh}\|/\sqrt{\Tcoh}$ converges in distribution to $\sqrt{\Gamma_{\Tcoh}/\Tcoh}$ with $\Gamma_{\Tcoh}\sim\mathrm{Gamma}(\Tcoh,1)$ without assuming Gaussian codebooks or peak block power.

Let $\mathcal U=(J_1,J_2,M_{\mathsf{blk}},\Omega)$, which fixes both raw blocks and amplitude $\varrho$.
Block independence of the phase sequence gives
\begin{align}
 I(\Delta_\phi\msep\mathcal U)
 &\le\frac1{m_{\mathsf{blk}}}I(\Delta_\phi^{m_{\mathsf{blk}}}\msep J_1,J_2\mid\Omega)
 \le\Tcoh(c_1+c_2).
 \label{eq:appendix-phase-mi}
\end{align}
For $\rho_n=\EE[(\bA_1^{\Tcoh})^*\bA_2^{\Tcoh}]/\Tcoh$, choose a deterministic $u_n$ with $|u_n|=1$ and $u_n\rho_n=|\rho_n|$.
Use $u_n$ only in the distance $Z=\|\bA_1^{\Tcoh}-u_n\bA_2^{\Tcoh}\|/\sqrt{\Tcoh}$ and the phase estimate $\widehat\Delta_\phi=\arg[(u_n\bX_2^{\Tcoh})^*\bX_1^{\Tcoh}]$, taking $\arg 0=0$.
For the wrapped error $\vartheta=(\Delta_\phi-\widehat\Delta_\phi)\bmod[-\pi,\pi)$, minimizing $Z^2$ over the candidate norm gives $Z^2\ge\varrho^2\sin^2\vartheta$ for $|\vartheta|\le\pi/2$ and $Z^2\ge\varrho^2$ otherwise.
Thus $\varrho|\vartheta|\le\pi Z$.

Setting $\delta_n=\EE[Z^2]$, fix thresholds $0<z<\bar z<\infty$ together with the $\mathcal U$-measurable event $\mathcal E=\{\varrho>z\}$ of probability $p_z=\Pr(\mathcal E)$ and bounded amplitude $\bar\varrho=\min(\varrho,\bar z)$.
Since $\mathcal U$ fixes the shift, the wrapped error and relative phase have the same conditional differential entropy.
For each realization of $\mathcal U$, the entropy in nats is at most $\ln(2\pi)$ off $\mathcal E$ and at most $\frac12\ln(2\pi^3 e\,\EE[Z^2\mid\mathcal U]/\bar\varrho^2)$ on $\mathcal E$ by the Gaussian entropy bound.
Averaging in~\eqref{eq:appendix-phase-mi} and applying Jensen's inequality on $\mathcal E$ gives
\begin{align}
 \Tcoh(c_1+c_2)\ln2
 &\ge\frac{p_z}{2}\ln\frac{2p_z}{\pi e\,\delta_n}
   +\EE\bigl[\mathbf 1_{\mathcal E}\ln\bar\varrho\bigr].
 \label{eq:appendix-truncated-slb}
\end{align}
At fixed cutoffs, weak convergence as $b\downarrow0$ suffices since $\mathbf 1_{\mathcal E}\ln\bar\varrho$ is bounded and continuous except possibly at $z$, which has zero limiting probability.
Taking $z\downarrow0$ and $\bar z\to\infty$ under the limiting law with $\EE[\ln\sqrt{\Gamma_{\Tcoh}/\Tcoh}]=\frac12(\psi(\Tcoh)-\ln\Tcoh)$ gives
\begin{align}
 \liminf_{n\to\infty}\delta_n&\ge 2\kT 2^{-2\Tcoh(c_1+c_2)},
 &\kT&=\frac{e^{\psi(\Tcoh)}}{\pi e\Tcoh}.
 \label{eq:appendix-delta-lb}
\end{align}
The power constraints give $\delta_n\le 2(1-|\rho_n|)$, proving~\eqref{eq:kT-correlation-bound}.

For the slope, choose codes with capacity gap and Fano loss $o(\sqrt b)$.
By Cauchy--Schwarz and the mode-$2$ mean-square limit, the original code satisfies $\operatorname{Re}\EE[(a\bA_1^{\Tcoh}+\sigma_2\bX_{\mathrm{b},2}^{\Tcoh})^*\bA_2^{\Tcoh}]/\Tcoh=a_2\operatorname{Re}\rho_n+o(1)\le a_2|\rho_n|+o(1)$.
Expanding the two-mode bound uniformly in $x\in[0,\Pb]$ gives
\begin{align}
 R_n&\le\OldRate+\frac{2a_2}{1+a_2^2}\frac{|\rho_n|+o(1)}{\ln2}\sqrt b+O(b),
 \label{eq:appendix-first-variation}
\end{align}
which combines with $\WeakCoeff(0)=2a_2/((1+a_2^2)\ln2)$ and~\eqref{eq:kT-correlation-bound} to prove~\eqref{eq:continuous-aligned-loss}.
\end{proof}
\section*{Acknowledgment}

We used Claude Code, OpenAI Codex, and Google Antigravity at different stages of this work to assist with analytical and interval-arithmetic verification workflows, literature cross-checking, figure generation, and manuscript drafting and editing across Sections~\ref{sec:introduction}--\ref{sec:conclusion} and Appendices~\ref{app:wringing}--\ref{app:radial}. We directed and independently verified all mathematical formulations, theorem statements, proofs, numerical experiments, and scientific conclusions, and assume full responsibility for the content of this article.

\bibliographystyle{IEEEtran}
\bibliography{JP_mimo_helper}

\end{document}